\documentclass[twocolumn,english,10pt,journal,letterpaper]{IEEEtran}
\usepackage[T1]{fontenc}
\usepackage{color}
\usepackage{babel}
\usepackage{array}
\usepackage{float}
\usepackage{multirow}
\usepackage{amsmath}
\usepackage{graphicx}
\usepackage[none]{hyphenat}
\usepackage{orcidlink}
\usepackage{amssymb}
\usepackage{mathtools}
\usepackage{subfigure}
\usepackage{hyperref}
\usepackage{cleveref}
\crefname{figure}{Fig.}{Fig.}
\crefname{equation}{}{}
\crefname{table}{Table}{Table}
\crefname{definition}{Definition}{Definitions}
\crefname{theorem}{Theorem}{Theorems}
\crefname{proposition}{Proposition}{Propositions}
\crefname{remark}{Remark}{Remarks}
\crefname{section}{Section}{Sections}
\crefformat{section}{Appendix~#2#1#3}
\Crefformat{section}{Appendix~#2#1#3}
\usepackage{makecell}   

\usepackage[switch,columnwise]{lineno}


\newcommand{\bs}[1]{\boldsymbol{#1}}

\usepackage{cite}
\usepackage{amsthm}
\newtheoremstyle{ieeedefinition}
  {}{}{}{}{\bfseries}{.}{ }{\thmname{#1}~\thmnumber{#2}\thmnote{ (#3)}}
\theoremstyle{ieeedefinition}
\newtheorem{definition}{Definition}

\newtheorem{theorem}{Theorem}
\newtheorem{remark}{Remark}

\begin{document}
\bstctlcite{IEEEtranBSTCTL:nodash}


\title{Stabilizing Mechanisms of System Support\\ in Converter-Dominated Power Systems:\\ A Unified Frequency-Domain Passivity Perspective}

\author{
Dongyeong~Lee~\orcidlink{0000-0002-6570-6464},~\IEEEmembership{Member,~IEEE}, Amr Saad~\orcidlink{0000-0002-8326-2481},~\IEEEmembership{Student Member,~IEEE}, Eros~Avdiaj~\orcidlink{0000-0003-1802-3342},~\IEEEmembership{Member,~IEEE},\\
Francisco J. Cifuentes Garcia~\orcidlink{0000-0003-0371-0641},~\IEEEmembership{Student Member,~IEEE}, and Jef~Beerten~\orcidlink{0000-0002-8756-2983},~\IEEEmembership{Senior Member,~IEEE}

\thanks{Dongyeong Lee, Amr Saad, Eros Avdiaj, Francisco Javier Cifuentes Garcia, and Jef Beerten are with ESAT-ELECTA, KU Leuven, Leuven 3000, Belgium, and also with EnergyVille-Etch, Genk 3600, Belgium (e-mail: dongyeong.lee@kuleuven.be).}
}

\maketitle
\begin{abstract}
Power converters are increasingly required to provide system support, which is intuitively expected to improve stability. 
However, control interactions hinder its deployment, and it remains unclear whether stronger support makes a system more stable. 
This paper shows analytically why stronger support alone does not guarantee improved small-signal stability, and under which conditions a stabilizing effect is guaranteed. 
The stabilizing effect of a device is assessed through its contribution to a unified stability certificate, and closed-form expressions for the rotated and conventional passivity indices reveal the underlying stabilizing mechanisms in each frequency band.
Below the fundamental frequency, the weaker of the synchronization and voltage support channels can limit the rotated passivity index, so strengthening the stronger channel alone may yield no improvement.
Above the fundamental frequency, the conventional passivity index depends mainly on the resistive behavior of the system, i.e., the real parts of its diagonal admittance elements, which stronger support may not provide.
Accordingly, system support is guaranteed to have a stabilizing effect when the rotated passivity index remains positive below the fundamental frequency and the system remains dissipative above it. 
Without this unified certificate, even the most supportive settings are not guaranteed to be stabilizing.
The identified stabilizing mechanisms explain why it is better to treat the two frequency ranges separately and give the unified certificate a physical interpretation. 
\end{abstract}


\section{Introduction}
\IEEEPARstart{A}{s} power grids become increasingly converter-dominated, maintaining system stability is one of the key challenges \cite{Balarko_SystemNeeds}.
Power converters are therefore expected to provide the voltage, frequency, and damping support traditionally provided by synchronous generators, referred to in this paper as system support.
These capabilities are even being formalized in technical requirements \cite{ENTSOE_GFM_Capabilities, AEMO_GFM_Spec}, and system support is emerging as a tradable service in stability markets \cite{Stability_Market}.
Nevertheless, the deployment of such support further raises concerns about control interactions \cite{Market_Pending}, as controls intended to enhance system stability may instead introduce destabilizing dynamics.

Grid-forming (GFM) control has attracted particular attention for its inherent system-support capabilities \cite{GFM_Review}, motivating efforts to quantify its system-support characteristics \cite{ESIG_Test} and examine their stability implications through frequency-domain (FD) analysis \cite{FDJB2}.
Grid-following (GFL) control can also provide support through supplementary controls.
However, it still remains an open question whether, and under what conditions, such support stabilizes the grid without instability from control interactions.

Passivity-based approaches, which provide sufficient conditions for stable interconnection, have been widely applied to address control-interaction concerns \cite{Passivity-VSC}.
However, immittance-based passivity is overly conservative in the sub-synchronous frequency range, where essential system support such as voltage and frequency control acts. 
Moreover, stability is certified only when the interconnected system satisfies the passivity condition over the entire frequency range, so passivity within a partial band does not guarantee stability \cite{bao2007,Gen_Pass_Sens}.
Nor does improving the passivity of an individual converter necessarily imply better system stability \cite{Passivity_Limit,Stabilizing_effects}.
The unified passivity-based stability condition in \cite{Unified_Passivity} addresses the band limitation by applying different passivity indices in different frequency bands and combining them into a single stability certificate. This band-wise choice has been developed further by applying rotated passivity (RP) below the fundamental frequency \cite{Chen_RP}, and it has been motivated by the network-side dynamics \cite{Rot_passivity}.
Although these works establish and motivate the band-wise choice, it remains unclear which subsystem characteristics limit the index in each band.
Passivity indices are also evaluated independently of the support provided, so they cannot show whether stronger support helps or harms stability.

Meanwhile, system support behavior can be described by the frequency-dependent relationships between active power and phase angle ($P_{ac}$$-$$\theta_{ac}$) and between reactive power and voltage magnitude ($Q_{ac}$$-$$|v_{ac}|$).
These relationships can be captured by the frequency-domain power-flow Jacobian (FD-JB) \cite{Dey2023}, which has been employed for the analysis of systems involving both GFL and GFM converters \cite{Cifuentes2024, FDJB2, Stabilizing_effects}.
However, how this support contributes to the stability certificate, thereby stabilizing the system, has not been established and explained analytically.
Consequently, it also remains unclear whether stronger support necessarily translates into improved stability.

This paper answers these questions by showing analytically why stronger support alone does not guarantee improved system stability, and under which conditions system support is guaranteed to have a stabilizing effect. 
Using the analytical correspondence between the FD-JB and the admittance, it derives closed-form expressions for the RP and passivity indices and identifies the subsystem characteristics that govern each frequency band. 
The analysis and detailed examination of those passivity indices reveal that, below the fundamental frequency, the RP index is governed by system support characteristics and is limited by the weaker of the synchronization support and voltage support.
Strengthening only the stronger channel therefore cannot raise the index.
Above the fundamental frequency, conventional passivity depends mainly on the system's resistive behavior. 
By identifying these underlying mechanisms, this paper provides a physical interpretation of the stabilizing effect of system support in terms of its contribution to the unified stability certificate. 
This interpretation also explains why treating the two frequency ranges separately is effective. 
As a result, the stabilizing effect of system support can be assessed analytically.

In the case studies, the most supportive grid-forming setting is unstable while a less supportive one remains stable, and electromagnetic transient (EMT) simulations of a detailed large-scale wind farm system further confirm the analysis.

The remainder of the paper is organized as follows. 
Section~\ref{sec:prelim} summarizes the preliminaries used in this paper, including passivity and the unified stability condition. 
Section~\ref{sec:fdjb} introduces the FD-JB, relates it to the admittance, and presents a case study in which the system with the most supportive control setting is unstable. Section~\ref{sec:stability} identifies the stabilizing mechanisms of system support below and above the fundamental frequency and verifies them on a detailed large-scale wind farm system. Section~\ref{sec:conclusion} concludes the paper.
\section{Frequency-Domain Stability Preliminaries}
This section recalls the FD system model and the stability conditions on which the analysis of this paper is built for mechanism analysis of system support in system stabilization.
The passivity theorem and its extension are reviewed first, followed by the unified stability condition, which generalizes the passivity indices with frequency-dependent multipliers.
The analysis of this paper focuses on small-signal stability in interconnected power systems, particularly the interactions among involved subsystems \cite{Kundur}.
\label{sec:prelim}

\subsection{Frequency-Domain System Model}
\begin{figure}[!t]
    \centering
    \includegraphics[width=0.475\textwidth]{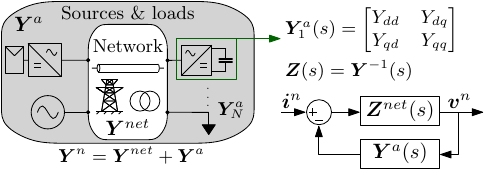}
    \caption{FD representation of power systems for small-signal analysis.}
    \label{fig:FD Modeling of System}
\end{figure}

This subsection introduces the FD formulation used for power system stability assessment \cite{On-Relationship, Root-Cause}. 
As illustrated in \cref{fig:FD Modeling of System}, the interconnected system can be represented through nodal admittance and closed-loop impedance formulations, expressed as follows:
\begin{equation}
\begin{cases}
    \boldsymbol{i}^n(s) = \underbrace{[\boldsymbol{Y}^{net}(s) + \boldsymbol{Y}^{a}(s)]}_{\boldsymbol{Y}^{n}} \boldsymbol{v}^n(s) \\
     \boldsymbol{v}^n(s) = \underbrace{[\boldsymbol{I}+\overbrace{\boldsymbol{Z}^{net}(s)\boldsymbol{Y}^a(s)}^{\boldsymbol{L}}]^{-1}\boldsymbol{Z}^{net}(s)}_{\boldsymbol{Z}^{cl}}\boldsymbol{i}^n(s)
\end{cases}    
\label{eq: system representation}
\end{equation}    \vspace{-0.4cm}
\begin{align}
&\boldsymbol{Y}^{net}=\boldsymbol{Y}^{e}+\boldsymbol{Y}^{c} \quad\&\quad \boldsymbol{Y}^{a}=\text{diag} (\boldsymbol{Y}^a_{1}, \cdots, \boldsymbol{Y}^{a}_N)\\
&\boldsymbol{Y}^{e}=\boldsymbol{\mathcal{I}_i}^T\boldsymbol{Y}^{b}\boldsymbol{\mathcal{I}_i}\,\,\&\,\,\boldsymbol{Y}^{sh}=\boldsymbol{Y}^a+\boldsymbol{Y}^c
\end{align}
where the superscripts $n$, $net$, $sh$, $a$, $b$, $c$, and $e$ denote the nodal, network, shunt components, active components, branches of the network, shunt components of the network, and edge admittance, respectively. 
The bold symbols denote vectors and matrices.
Here, active components denote the controlled devices such as voltage-source converters (VSCs), etc.
For a network with $N$ nodes and $B$ branches, its nodal voltages and currents are denoted by $\boldsymbol{v^n}(s) = [\boldsymbol{v}_1^T, \cdots, \boldsymbol{v}_N^T]^T \in \mathbb{C}^{2N\times 1}$ and $\boldsymbol{i^n}(s) = [\boldsymbol{i}_1^T, \cdots, \boldsymbol{i}_N^T]^T \in \mathbb{C}^{2N\times 1}$, respectively.
Each voltage and current vector is defined in the $dq$-frame.
$\boldsymbol{I}\in\mathbb{R}^{2N\times 2N}$ is $2N$-dimensional identity matrix. 
Additionally, $\boldsymbol{\mathcal{I}_i}\in\mathbb{R}^{2B\times 2N}$ represents the incidence matrix containing system topology information.
The methods for representing systems using $\boldsymbol{Y^n}(s)$ and $\boldsymbol{Z^{cl}}(s)$ are referred to as the nodal admittance model and the closed-loop impedance model, respectively, where $\boldsymbol{L}$ denotes the system's loop-gain. 
Each admittance is represented as $\boldsymbol{Y}(j\omega) = [Y_{dd}(j\omega), Y_{dq}(j\omega); Y_{qd}(j\omega), Y_{qq}(j\omega)]\in\mathbb{C}^{2\times2}$. 
These two FD system models are equivalent, as one is the inverse of the other \cite{Root-Cause}.

The closed-loop system $\bs{Z}^{cl}$ is said to be stable if
\begin{equation}
    \det(\bs{I}+\tau \bs{Z}^{net}(j\omega)\bs{Y}^a(j\omega))\neq0,\quad\forall (\tau,\,\omega)\in[0,1]\times\mathbb{R},
    \label{eq: GNC}
\end{equation}
provided that $\bs{Z}^{net}$ and $\bs{Y}^a$ are stable. 
At $\tau=0$, the determinant equals one, corresponding to zero encirclements of the origin. 
As $\tau$ varies continuously from 0 to 1, \cref{eq: GNC} ensures that the determinant remains nonzero, preventing the Nyquist contour from crossing the origin, which implies closed-loop stability by the generalized Nyquist criterion. 

\subsection{Passivity Theorem}
\begin{definition}
\label{theorem: passivity theorem}
An $N\times N$ proper rational transfer matrix $\boldsymbol{G}(s)$ 
is called strictly positive real if \cite{Khalil2002}
\begin{enumerate}
    \item $\boldsymbol{G}(s)$ has no poles in $\Re(s) > 0$
    \item The matrix $\boldsymbol{G}(j\omega) + 
    \boldsymbol{G}^\dagger(j\omega)$ is positive definite $\forall\,\omega$ where $j\omega$ is not a pole of $\boldsymbol{G}(s)$ (if it is positive semidefinite, it is called positive real.)
\end{enumerate}
where the superscript $\dagger$ denotes the Hermitian transpose of a matrix.
\end{definition}

\begin{definition}
{The passivity index of $\boldsymbol{G}(s)$ can be evaluated based on input-output property $\boldsymbol{y}(s) = \boldsymbol{G}(s)\boldsymbol{u}(s)$ at $s=j \omega$ as \cite{bao2007}.
\begin{equation}\label{eq:passivity_idx}
    \underline{\Lambda}(\boldsymbol{G}(j\omega) +\boldsymbol{G}^\dagger(j\omega))
    = 
    \min\Big(\mathrm{eig}\big(\boldsymbol{G}(j\omega) + \boldsymbol{G}^\dagger(j\omega)\big)\Big) 
\end{equation}
where $\underline{\Lambda}(\cdot)$ denotes the minimum of a given sorted-eigenvalue set $\boldsymbol{\Lambda}=\text{eig}(\boldsymbol{G}+\boldsymbol{G}^\dagger)\in\mathbb{R}^N$, i.e., $\underline{\Lambda}=\text{min}\{\Lambda_1,\Lambda_2,\cdots,\Lambda_N\}$.} 
\end{definition}

\begin{theorem}
Consider the well-posed negative-feedback interconnection of two 
systems $G_1$ and $G_2$. If both $G_1$ and $G_2$ are positive real and at least one of them is strictly positive real in the sense of Definition 1, the closed-loop interconnection is stable for any such pair \cite{Khalil2002}.
\label{theorem: Passivity Theorem}
\end{theorem}
\begin{remark}
\Cref{theorem: Passivity Theorem} provides a sufficient but not necessary condition. Its decentralized nature is what makes passivity attractive for converter-dominated systems, where the network impedance $\bs{Z}^{net}$ seen by $\bs{Y}^a$ is uncertain and possibly time-varying, but passive. The same property, however, is also the source of its conservatism: a non-passive frequency band does not imply instability, but only that the device-level criterion no longer guarantees stability, which must then be assessed from the interaction with the actual network. This limitation is particularly restrictive at low frequencies, where converters are typically hard to render passive, precisely in the range where system support acts \cite{Passivity_Limit,Dey2023}.
\end{remark}
\begin{figure}[!t]
    \centering
    \includegraphics[width=0.475\textwidth]{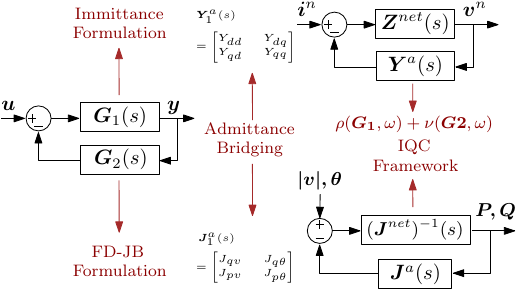}
    \caption{Illustration of different frequency-domain formulations.}
    \label{fig:Different FD representation of the system}
\end{figure}
\subsection{Extended Passivity Theorem} 
The conservatism of the passivity approach can be partially reduced by exploiting the concepts of excess and shortage of the passivity indices, which lead to the extended passivity theorem \cite{bao2007}.
To formalize this idea, we recall the FD input and output passivity indices with the extended passivity theorem.

\begin{definition} 
For a stable linear system $\boldsymbol{G}(s)$, the 
input feedforward passivity index at frequency $\omega$ is
\begin{equation}\label{nu_EXP}
    \nu(\boldsymbol{G}(s), \omega) \triangleq 
    \underline{\Lambda}\big(\boldsymbol{G}(j\omega) + 
    \boldsymbol{G}^\dagger(j\omega)\big)
\end{equation}
and the output feedback passivity index at frequency 
$\omega$ is
\begin{equation}\label{rho_EXP}
    \rho(\boldsymbol{G}(s), \omega) \triangleq 
    \underline{\Lambda}\big(\boldsymbol{G}^{-1}(j\omega) + 
    \boldsymbol{G}^{-\dagger}(j\omega)\big)
\end{equation}
where a positive value of $\nu$ (or $\rho$) indicates excess passivity, while a negative value indicates a shortage of passivity.
\end{definition}
\begin{theorem}
Consider the well-posed negative-feedback interconnection of two
systems $\bs{G_1}$ and $\bs{G_2}$, where $\bs{G_1}^{-1}$
and $\bs{G_2}$ are stable.
The closed-loop interconnection is stable if \cite{bao2007}
\begin{equation}
\begin{gathered}
\nu(\bs{G_2},\omega) + \rho(\bs{G_1},\omega) > 0,
\end{gathered}
\qquad \forall\, \omega \in \mathbb{R}
\end{equation}
\label{Theorem: Extended passivity theorem}
\end{theorem}
\begin{remark}
\Cref{Theorem: Extended passivity theorem} relaxes \Cref{theorem: Passivity Theorem} by allowing either subsystem to be non-passive over a given frequency band.
Moreover, this can be further relaxed via nodal passivity indices \cite{Gen_Pass_Sens} 
\begin{equation}
    \underline{\Lambda}(\boldsymbol{\mathcal{H}}^n) = 
    \underline{\Lambda}(\boldsymbol{\mathcal{H}}^{net} + \boldsymbol{\mathcal{H}}^a) 
    \geq \underline{\Lambda}(\boldsymbol{\mathcal{H}}^{net}) + 
    \underline{\Lambda}(\boldsymbol{\mathcal{H}}^a)
    \label{eq: Weyl}
\end{equation}
where  $\bs{\mathcal{H}}\triangleq\bs{Y}+\bs{Y}^\dagger$ with arbitrary admittance matrix $\bs{Y}$ and superscripts denote its used admittance, e.g., $\bs{\mathcal{H}}^n=\bs{Y}^n+\bs{Y}^{n\dagger}$.
A shortage of passivity in one subsystem, indicated by a negative index, no longer invalidates the stability certificate provided that the counterpart exhibits a sufficient excess at the same frequency. 
This is the price paid for the reduced conservatism, and it is also the point at which the network representation enters the analysis.
\end{remark}

\subsection{Stability Condition With Frequency-Dependent Multipliers}
Consider the well-posed negative-feedback interconnection of two stable
LTI systems $\bs{G_1}$ and $\bs{G_2}$, with $\bs{G_1}(j\omega)$ nonsingular. 
For any given $\bs{Q}(\omega)\succeq 0$ and arbitrary $\bs{S}(\omega)$, the following indices are defined within the integral quadratic constraint (IQC) framework \cite{Unified_Passivity}
\begin{align}
\rho(\omega)
={}& \underline{\Lambda}\big(
 \bs{G_1}^{-\dagger}(j\omega) \bs{Q}(\omega) \bs{G_1}^{-1}(j\omega)
 +\bs{G_1}^{-\dagger}(j\omega)\bs{S}^\dagger(\omega)\nonumber\\
 &+\bs{S}(\omega) \bs{G_1}^{-1}(j\omega)\big)
\label{eq:rho_iqc}\\
\nu(\omega)
={}& \underline{\Lambda}\big(
 -\bs{G_2}^\dagger(j\omega) \bs{Q}(\omega) \bs{G_2}(j\omega)
 +\bs{S}(\omega) \bs{G_2}(j\omega)\nonumber\\
 &+\bs{G_2}^\dagger(j\omega) \bs{S}^\dagger(\omega)\big)
\label{eq:nu_iqc}
\end{align}
For the considered choice of $\bs{Q}(\omega)$ and $\bs{S}(\omega)$, the IQC
theorem guarantees stability of the closed-loop interconnection if
\begin{equation}
\rho(\omega)>0,
\qquad
\rho(\omega)+\nu(\omega)>0,
\quad \forall\,\omega\in\mathbb{R}.
\label{eq:iqc_stability_condition}
\end{equation}

Different choices of $\bs{Q}(\omega)$ and $\bs{S}(\omega)$ lead to different stability conditions. In particular, setting $\bs{Q}=0$ and $\bs{S}=\bs{I}$ recovers the passivity indices defined in \eqref{nu_EXP} and \eqref{rho_EXP}. The flexibility to select the matrices $\bs{Q}(\omega)$ and $\bs{S}(\omega)$ at each frequency enables the IQC framework to provide potentially less conservative stability conditions than the extended passivity theorem.
The different FD representations of the subsystems' interconnection are illustrated in \cref{fig:Different FD representation of the system}.

\section{Missing Link Between System Support\\ and System Stabilizing Effects}
\label{sec:fdjb}
This section first examines the FD-JB $\bs{J}(j\omega)$, which quantifies system-support characteristics but has no direct and analytical link to stability yet. 
An analytical bridge between $\bs{J}(j\omega)$ and the admittance representation is then derived, and the resulting support characterization is validated through EMT simulations. 
Finally, a case study shows that the system with the most supportive setting can still be unstable, i.e., fails to stabilize the system, and it shows that conventional passivity indices alone cannot explain why. 
These missing links motivate the stabilizing mechanism analysis in the next section.
\subsection{FD-JB as a Measure of System Support}
This subsection expresses the FD-JB in terms of the converter admittance, so that system support can be quantified from the same admittance model used to examine system-wise interaction stability.
Linearizing the AC-side active and reactive powers of the device in the $dq$ frame ($d$-axis oriented, $q$-axis leading) yields
\begin{align}
    \Delta P_{ac}(s)&=v_{d,0}\Delta i_d + v_{q,0}\Delta i_{q}+  i_{d,0}\Delta v_{d} + i_{q,0}\Delta v_{q}
    \label{eq: P_ac small}\\
    \Delta Q_{ac}(s)&=v_{q,0}\Delta i_{d}-v_{d,0}\Delta i_q - i_{q,0}\Delta v_d + i_{d,0}\Delta v_q
    \label{eq: Q_ac small}
\end{align}
where subscript $0$ denotes the steady-state operating point, and power is defined as positive when flowing out of the converter.
From \cref{eq: P_ac small,eq: Q_ac small}, the admittance $\boldsymbol{Y}$  can be found as
\begin{equation}
        \Delta\boldsymbol{i_{dq}}(j\omega)=\boldsymbol{Y}(j\omega)\Delta\boldsymbol{v_{dq}}(j\omega)
        \label{eq: dqdc currents admittance voltages}
\end{equation}
where $\boldsymbol{i_{dq}}(j\omega)=[i_d(j\omega), i_q(j\omega)]^T\in\mathbb{C}^{2\times1}$,  $\boldsymbol{v_{dq}}(j\omega)=[v_d(j\omega), v_q(j\omega)]^T\in\mathbb{C}^{2\times1}$ are the $dq$-axis current and voltage vectors.
$|v_{ac}|, \theta_{ac}$ denote the voltage magnitude and phase angle of the device under test (DUT).
The FD-JB $\bs{J}(j\omega)$ enables the evaluation of system dynamic characteristics at $\omega$ with the power system operation aspects ($P_{ac}, Q_{ac}$ with respect to $|v_{ac}|,\theta_{ac}$), which can be expressed as
\begin{equation}
\label{eq:FD-JB}
\begin{split}
    \bs{J}(j\omega)
    &=\begin{bmatrix}
    \partial Q_{ac}/\partial |v_{ac}| &
    \partial Q_{ac}/\partial \theta_{ac}\\
    \partial P_{ac}/ \partial|v_{ac}| &
    \partial P_{ac}/\partial \theta_{ac}
    \end{bmatrix}\\
    &=\begin{bmatrix}
    J_{q_{ac}v_{ac}} & J_{q_{ac}\theta_{ac}}\\
    J_{p_{ac}v_{ac}} & J_{p_{ac}\theta_{ac}}    
    \end{bmatrix}
\end{split}
\end{equation}
\begin{figure}[!t]
    \centering    \includegraphics[width=0.475\textwidth]{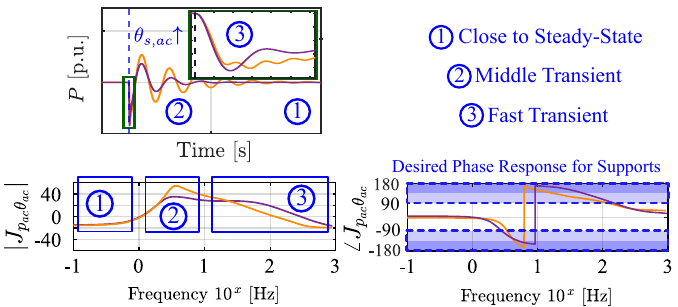}
    \caption{Illustration of interpreting the system support characteristics.}
    \label{fig:Illustration of FD-JB Interpretation}
\end{figure}
For the sake of conciseness, ($j\omega$) is omitted hereafter.
$\bs{J}$ is derived through the mathematical derivation below based on $\bs{Y}$, which enables its efficient calculation.
To this end, the voltage magnitude and phase angle at the interconnection point are expressed as
\begin{equation}
    |v_{ac}|=\sqrt{v_{d}^2+v_q^2},\quad     \theta_{ac}=\tan^{-1}(\frac{v_q}{v_d})
    \label{eq: vdq vtheta}
\end{equation}
where $v_{d}=|v_{ac}|\cos\theta_{ac}, v_q=|v_{ac}|\sin\theta_{ac}$.
Under the assumptions $v_{q,0}=\theta_{ac,0}=0$, $v_{d}$ and $v_{q}$ are linearized as
\begin{equation}
    v_d=|v_{ac}|_0+\Delta|v_{ac}|
    \label{eq: vd lin}
\end{equation}
\begin{equation}
    v_q=|v_{ac}|_0\Delta\theta_{ac}
    \label{eq: vq lin}
\end{equation}
Then, $\Delta\bs{v_{dq}}$ and $\Delta\bs{i_{dq}}$ in \cref{eq: P_ac small,eq: Q_ac small} are replaced by \cref{eq: dqdc currents admittance voltages,eq: vd lin,eq: vq lin}.
Accordingly, $\bs{J}$ can be found as
\begin{equation}
\begin{aligned}
\Delta P_{\mathrm{ac}}
&= v_{d,0}\big(Y_{dd}\Delta v_{d} + Y_{dq}\Delta v_{q}\big)+ i_{d,0}\Delta v_{d} \\
 &\quad+ v_{q,0}\big(Y_{qd}\Delta v_{d} + Y_{qq}\Delta v_{q}\big)+ i_{q,0}\Delta v_{q}\\
&=
\underbrace{(v_{d,0}Y_{dd} + v_{q,0}Y_{qd} + i_{d,0})}_{J_{p_{ac}v_{ac}}}\,\Delta |v_{ac}|\\
&\quad+ \underbrace{(v_{d,0}Y_{dq} + v_{q,0}Y_{qq} + i_{q,0})}_{J_{p_{ac}\theta_{ac}}}\,\Delta \theta_{ac}
\end{aligned}
\label{eq: bridging of active power}
\end{equation}
\begin{equation}
\begin{aligned}
\Delta Q_{\mathrm{ac}}
&= -v_{d,0}\big(Y_{qd}\Delta v_{d} + Y_{qq}\Delta v_{q}\big)- i_{q,0}\Delta v_{d}\\
&  \quad+ v_{q,0}\big(Y_{dd}\Delta v_{d} + Y_{dq}\Delta v_{q} \big)+ i_{d,0}\Delta v_{q}
\\ &=
\underbrace{(-v_{d,0}Y_{qd} + v_{q,0}Y_{dd} - i_{q,0})}_{J_{q_{ac}v_{ac}}}\,\Delta |v_{ac}|\\
& \quad+ \underbrace{(-v_{d,0}Y_{qq} + v_{q,0}Y_{dq} + i_{d,0})}_{J_{q_{ac}\theta_{ac}}}\,\Delta \theta_{ac}
\end{aligned}
\label{eq: bridging of reactive power}
\end{equation}
Based on \cref{eq: bridging of active power} and \cref{eq: bridging of reactive power}, the FD-JB is obtained directly from the admittance as
\begin{align}
\begin{bmatrix}
\Delta Q_{\mathrm{ac}}\\[3pt]
\Delta P_{\mathrm{ac}} 
\end{bmatrix}
&=
\underbrace{\
\begin{bmatrix}
J_{q_{ac}v_{ac}} & J_{q_{ac}\theta_{ac}} \\[3pt]
J_{p_{ac}v_{ac}} & J_{p_{ac}\theta_{ac}} 
\end{bmatrix}
}_{\bs{J}}
\begin{bmatrix}
        \Delta |v_{ac}|\\
        \Delta \theta_{ac} 
    \end{bmatrix}
\end{align}

As a result, $\bs{J}$ quantifies the device's system support capabilities, with respect to changes in $|v_{ac}|$ and $\theta_{ac}$ at its interconnection points.
The bridge between $\bs{J}$ and $\bs{Y}$ implies $\bs{J}$ also inherits the device's dynamic influences on the system stability as $\bs{Y}$ does, while providing a more operational interpretation of its system-supportive characteristics \cite{Dey2023}.

\Cref{fig:Illustration of FD-JB Interpretation} illustrates how the results are interpreted, using $J_{p_{ac}\theta_{ac}}$ for two cases (purple and orange) and their $P$-$\theta_{ac}$ time-domain responses.
The frequency range is divided into three bands according to the time scale of the response, around the range in which the voltage-source behavior of GFM resources is assessed, i.e., 4 to 40 Hz \cite{ESIG_Test}.
Below about 4 Hz, the response covers the slower part of the transient, which is close to the steady-state behavior.
From about 4 Hz to 40 Hz, it reflects the middle transient (sub-transient) response that follows a disturbance, where GFM control's instantaneous system support is mainly expected.
Above about 40 Hz, it reflects the faster part of the transient.
These boundaries are motivated by \cite{ESIG_Test} and are indicative rather than exact, since the frequency at which each control function acts depends on its tuning and design.
A higher magnitude denotes a stronger response from the subsystem, and the phase indicates the direction of the response relative to the system change. 
Therefore, the desired GFM response for system support has a larger magnitude and a phase response closer to 180$^\circ$, reflecting the resisting behavior to system changes.

\subsection{Support Characteristics of Different Converter Controls}
Using analytic FD-JBs, the system support capabilities of the subsystem can be evaluated.
To confirm the effectiveness of FD-JB for quantifying the system support characteristics, various control strategies are examined and compared in this subsection.
The control scheme includes a virtual synchronous machine (VSM) for GFM with virtual inductance $L_v$ and GFL with frequency and voltage droop between $f_{ac}$ and $v_{ac}$ as $e_p=K_{f}(f^*_{ac}-f_{ac})+P^*_{ac}-P_{ac}$ or $e_q=K_{ac}(v_{ac}-v_{ac}^*)+Q^*_{ac}-Q_{ac}$. 
$e$ and superscript * denote the error and reference signals for control loops with droop gains $K_{f}$ and $K_{ac}$. 
Details of the control schemes and models can be found in \cite{IET_Supporting}, and the parameters are listed in \cref{sec: Appendix B Used Parameters}.
\begin{figure}[!t]
    \centering
    \includegraphics[width=0.495\textwidth]{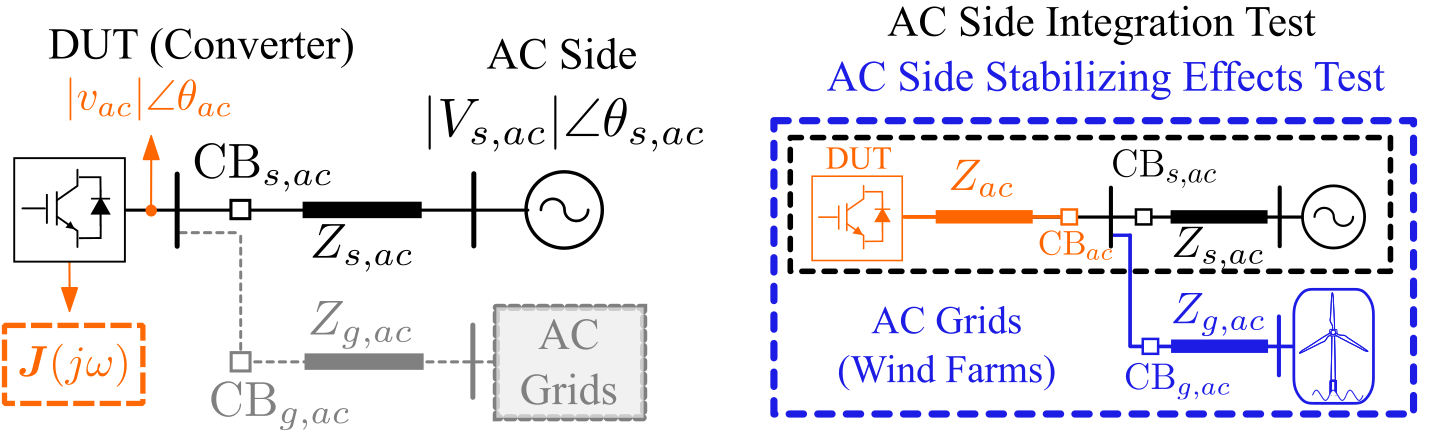}
    \caption{Testing framework illustration for support and stabilization analysis.}
    \label{fig:Testing framework of system support and stabilization}
\end{figure}
\begin{figure}[!t]
    \centering
    \includegraphics[width=0.495\textwidth]{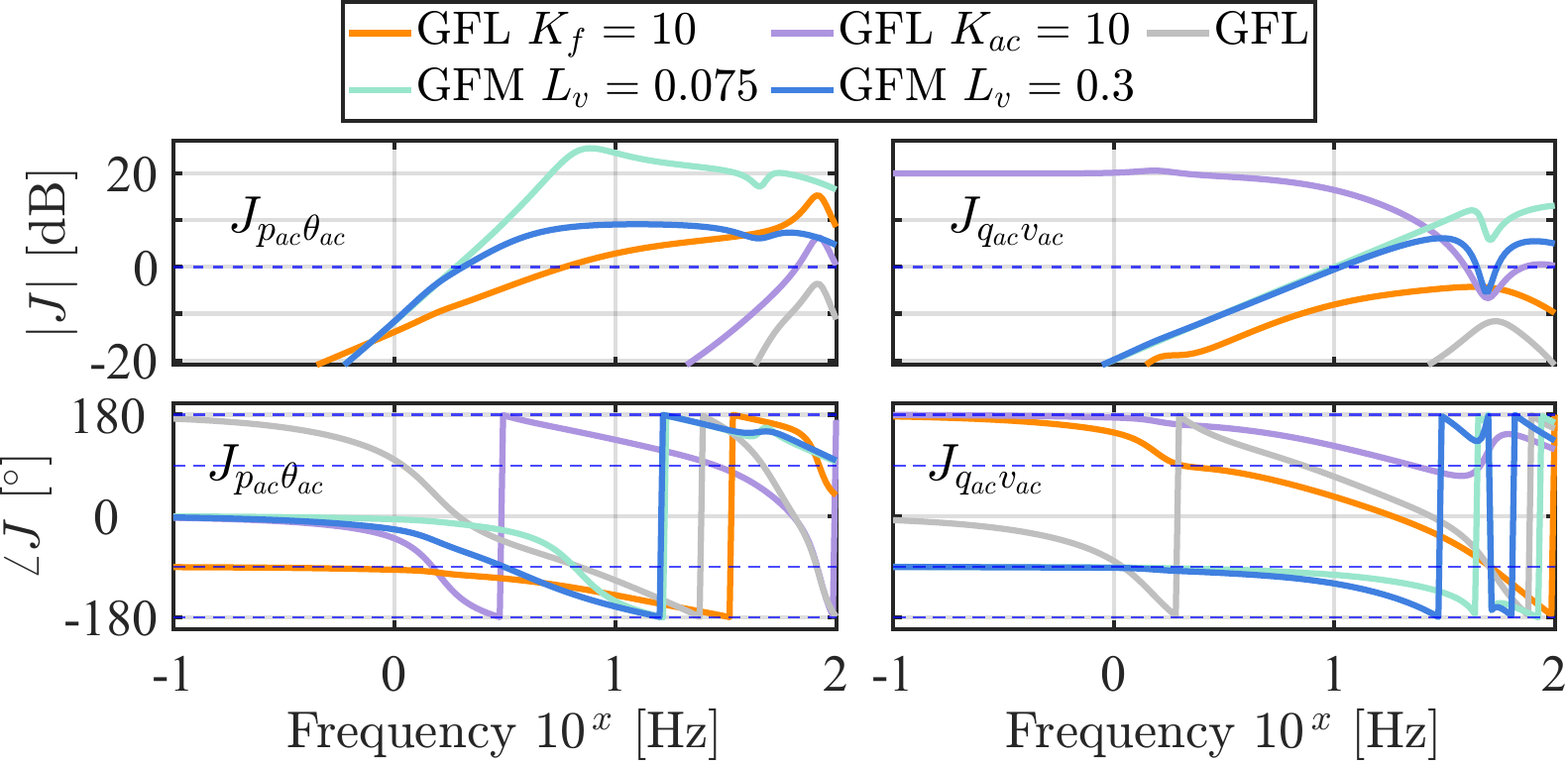}
    \caption{Support quantification via the FD-JB for different controls.}
    \label{fig:FD-JB Results}
\end{figure}

The test system illustration is presented in \cref{fig:Testing framework of system support and stabilization}.
To validate the identified system support capabilities, $|Z_{s,ac}|=0$ and the open-switch state of $\text{CB}_{g,ac}$ are considered.  
The system support quantification results via FD-JB are presented in \cref{fig:FD-JB Results}.
The results show that a lower $L_v$ in the GFM case yields a higher magnitude of $J_{p_{ac}\theta_{ac}}$, and the voltage droop case in the GFL case yields a higher magnitude of $J_{q_{ac}v_{ac}}$ with a phase response closer to 180$^\circ$, which leads to stronger system support characteristics.
While GFM shows higher magnitudes at relatively high frequencies, the GFL case with $K_{ac}$ shows higher magnitudes in the low-frequency region, which implies that GFM provides instantaneous system support whereas droop support acts closer to steady state.
The EMT validations of identified system-support characteristics are conducted and presented in \cref{fig:EMT validation of system support}.
A step in $\theta_{s,ac}$ of 1$^\circ$ is applied at $t = 0.5$~s and a step in $|v_{s,ac}|$ of -0.01 p.u. at $t = 1.5$~s.
As a result, it confirms that the FD-JB well reflects the subsystem's system-supportive characteristics.
However, whether these support characteristics lead to system-stabilizing effects is still unclear and remains to be examined.



\subsection{Stronger Support Without Stabilization}
To test whether stronger support leads to a stronger stabilizing effect, the DUT is connected together with a subgrid by closing $\text{CB}_{g,ac}$ in \cref{fig:Testing framework of system support and stabilization}. 
The subgrid consists of the aggregated GFL wind farm behind $Z_{g,ac}$ and the Thevenin equivalent of the main grid with impedance $Z_{s,ac}$.

\begin{figure}[!t]
    \centering
    \includegraphics[width=0.495\textwidth]{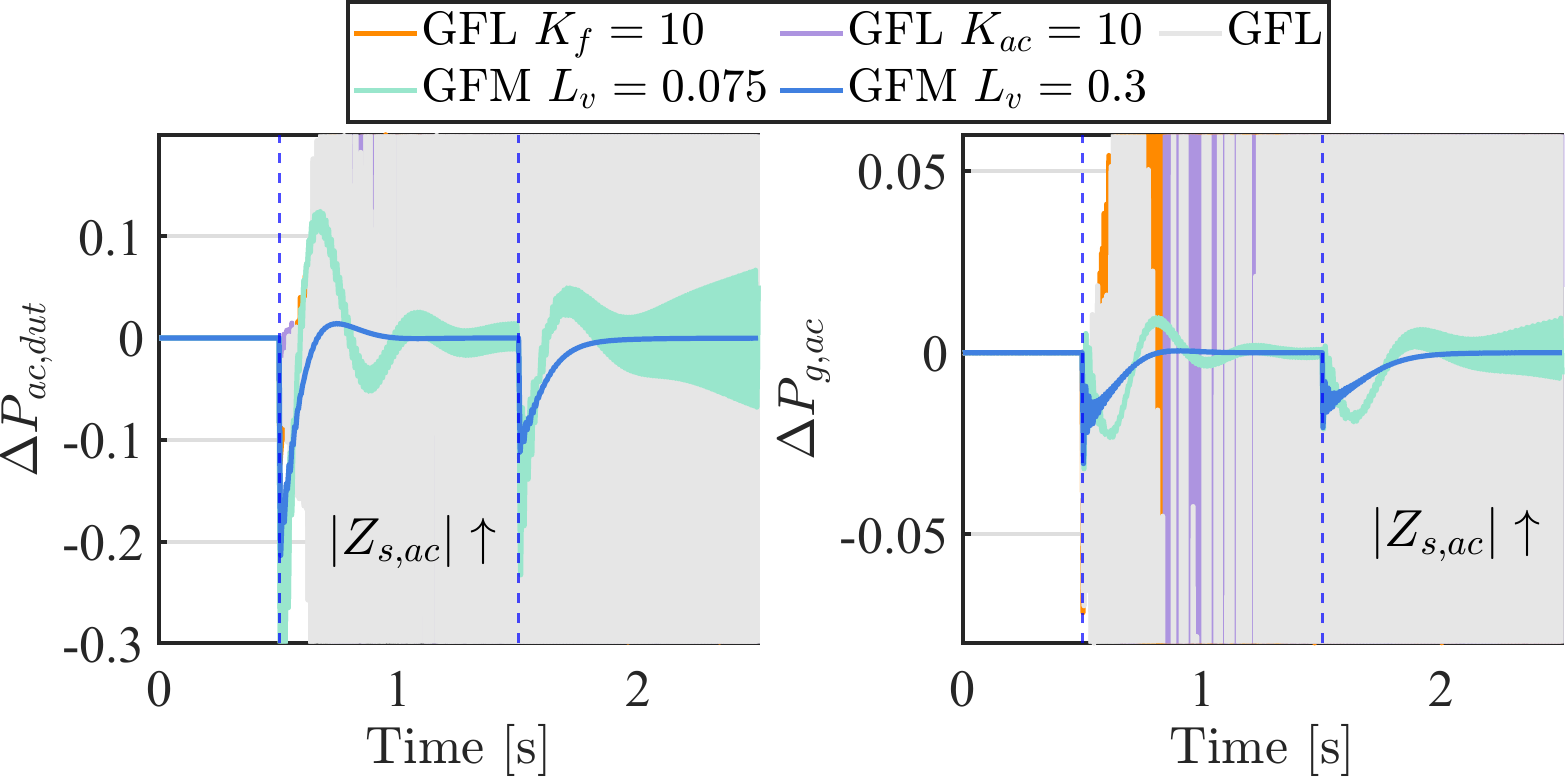}
    \caption{Stabilizing effects test with the subgrid under weak-grid conditions.}
    \label{fig: Stabilizing Effects Test}
\end{figure}

The EMT results of testing the stabilizing effects are presented in \cref{fig: Stabilizing Effects Test}. 
It is shown that only the GFM case with $L_v=0.3$ remains stable as $|Z_{s,ac}|$ increases to 0.2~p.u. at 0.5~s and 0.25~p.u. at 1.5~s with a pure inductive grid, while the GFL cases and GFM with $L_v=0.075$ become unstable. 
Hence, it can be concluded that the stronger support, i.e., the lower $L_v$ of $0.075$, does not necessarily translate into a better stabilizing effect.
Here, stronger support refers to a larger magnitude of $J_{p_{ac}\theta_{ac}}$ with a phase closer to $180^\circ$ in the band where GFM support is expected, as shown in \cref{fig:FD-JB Results}.
Since $L_v$ also reshapes the admittance at higher frequencies, a single support parameter acts on both frequency ranges, which is why support and stabilization must be evaluated together.
This observation is consistent with the concerns over sub-synchronous interaction risks that hold back the adoption of so-called stabilizing assets via the stability market \cite{Market_Pending}.

\begin{figure}[!t]
    \centering
    \includegraphics[width=0.495\textwidth]{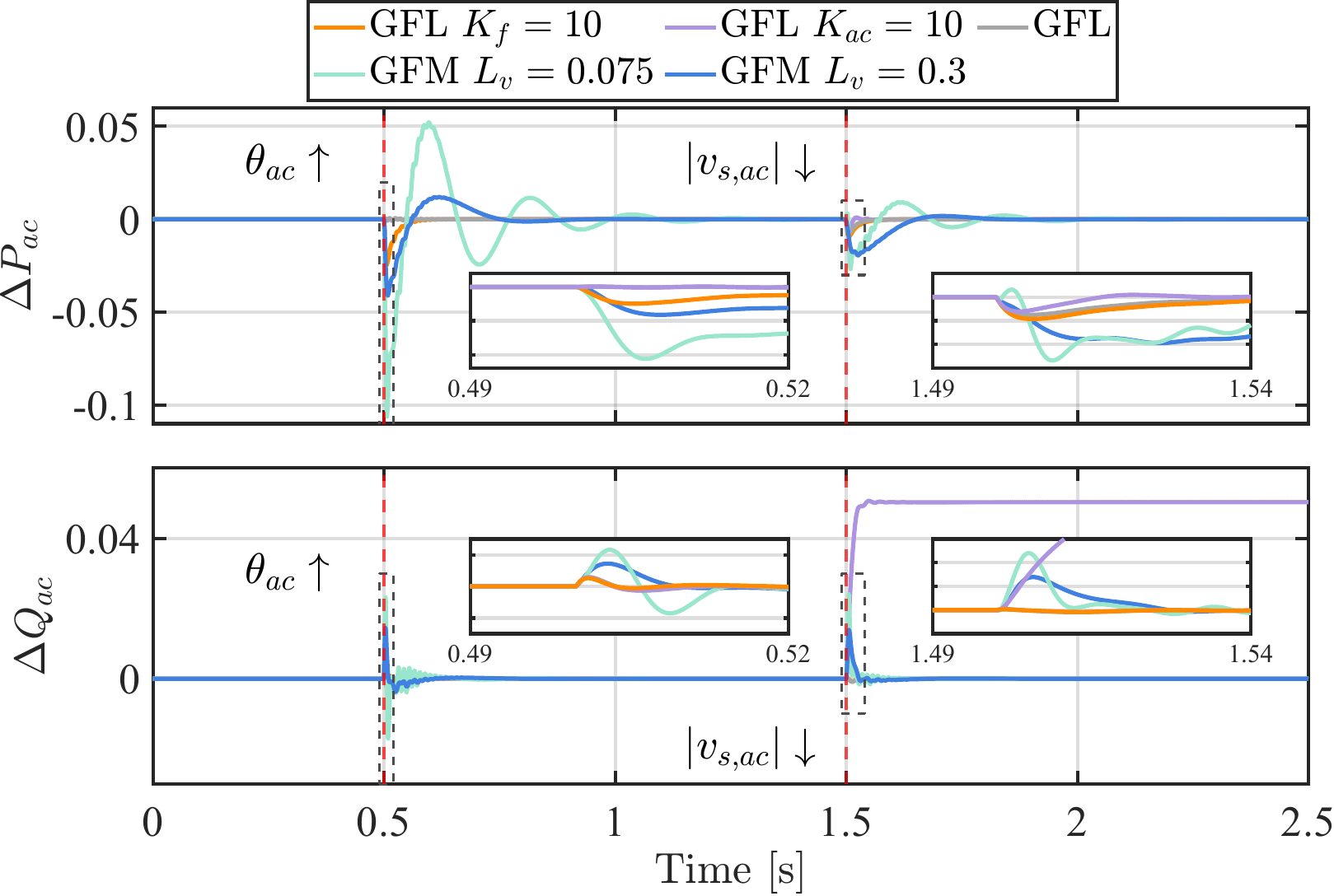}
    \caption{System support characteristics test results.}
    \label{fig:EMT validation of system support} 
\end{figure}

\begin{figure}[!t]
    \centering    \includegraphics[width=0.495\textwidth]{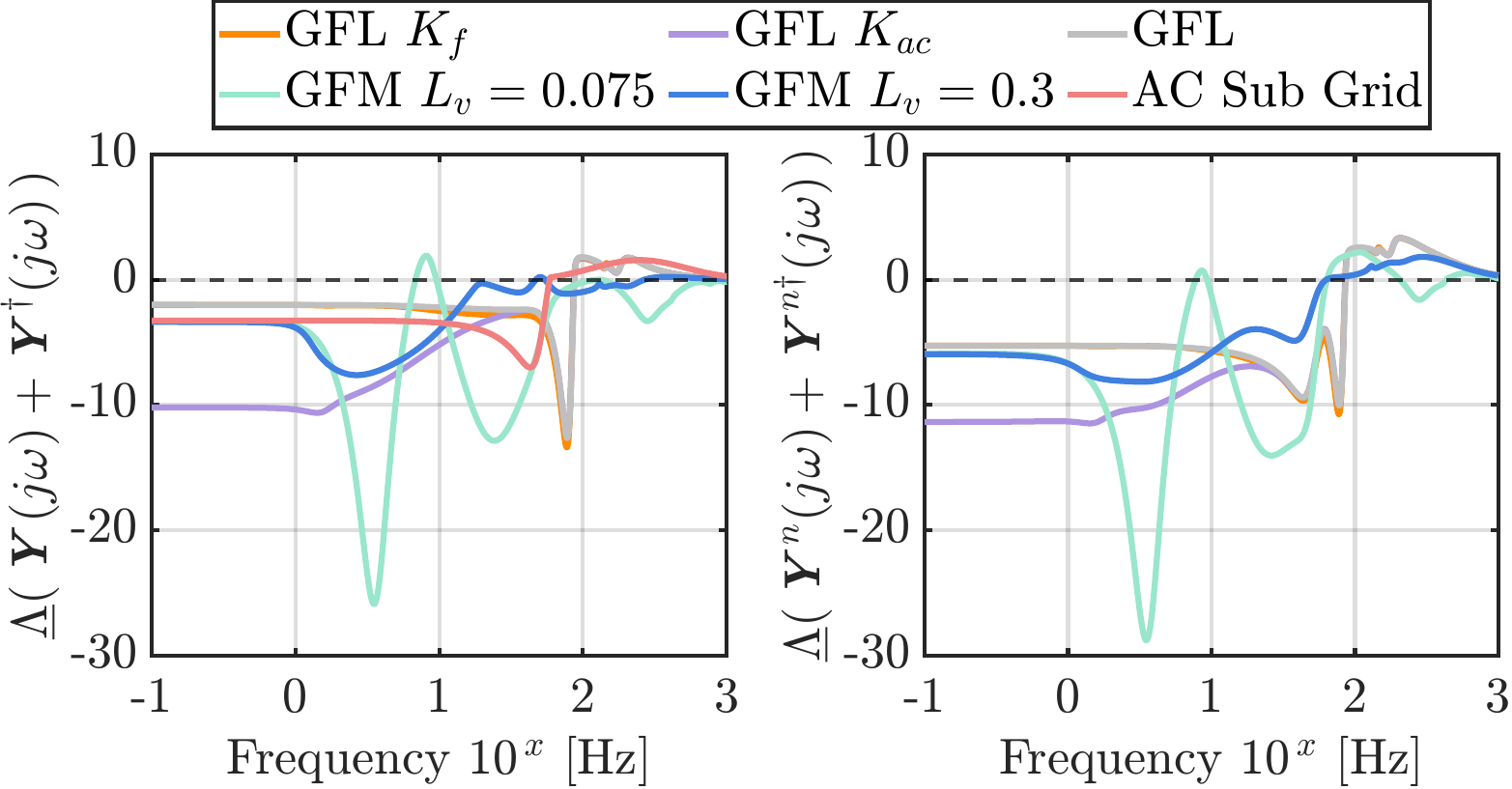}
    \caption{Device and nodal admittance passivity analysis results.}
    \label{fig:Pitfalls Passivity Analysis}
\end{figure}

To gain further insight, the passivity analyses are carried out, and the results of the device and nodal passivity indices are presented in \cref{fig:Pitfalls Passivity Analysis}. 
At the device level, all control cases exhibit non-passive characteristics at low frequencies, and GFM $L_v = 0.075$ shows markedly more negative passivity indices. 
The nodal indices, which include the subgrid, show the same trend. 
Passivity is therefore informative only at relatively high frequencies, for all cases.
Notably, GFM $L_v = 0.075$, which provides the strongest support in \cref{fig:FD-JB Results,fig:EMT validation of system support}, also has the widest non-passive region including the high frequencies.

However, passivity over a partial band or a more negative index does not establish whether this drives the instability.
To examine the instability further, the unstable frequency is characterized using the phase-shift criterion (PSC) in \eqref{eq:PSC} \cite{PSC} by denoting
\begin{equation}
    \bs{Z}^{cl}=\frac{\text{adj}(\bs{I}+\bs{L})}{\text{det}(\bs{I}+\bs{L})}\bs{Z}^{net}=\text{adj}(\bs{I}+\bs{L})\bs{Z}^{net}\prod\limits_{i=1}^{2N} (1+\Lambda_i^{cl})^{-1}
\end{equation}
\begin{equation}
\big(1+\Lambda_i^{cl}(s)\big)^{-1} =
\frac{\prod_{j=1}^{n_{z,i}} (s - z_{j,i})}{\prod_{j=1}^{n_{p,i}} (s - p_{j,i})}
\end{equation}
\begin{equation}\label{eq:PSC}
\left.\frac{\partial \angle \big(1+\Lambda_i^{cl}\big)^{-1}}{\partial \omega}\right|_{\omega^\star}
\approx -\frac{1}{\zeta\,\omega_n} > 0
\;\Leftrightarrow\; \zeta < 0 \;\; 
\end{equation}
where $z_{j,i}$ and $p_{j,i}$ are the $j$-th zeros and poles of $(1+\Lambda_i^{cl})^{-1}$ among $n_{z,i}$ zeros and $n_{p,i}$ poles, which are in general complex, and $\omega^\star$ is the frequency where $|1+\Lambda_i^{cl}(j\omega)|^{-1}$ peaks.
$\zeta$ and $\omega_n$ denote the damping ratio and natural frequency of the dominant pole pair.

The PSC results in \cref{fig:PSC Analysis} identify unstable resonance modes around 80 Hz for the GFL cases and around 67 Hz for the GFM case with $L_v = 0.075$. 
All of these modes lie at the frequencies where the nodal passivity index is negative. 
This also suggests that the instability stems from a lack of passivity above the fundamental frequency. 
The GFM case with $L_v = 0.075$ is unstable even though it shows the strongest support in \cref{fig:FD-JB Results}. 
This suggests that the stronger support does not necessarily translate into a better system stability margin.
This interpretation remains indicative, however, since a more negative passivity index does not imply a smaller stability margin, and applying the passivity theorem to only a partial frequency band provides no rigorous stability guarantee, even within the passive region \cite{Passivity_Limit}.

Taken together, these results reveal the drawbacks of pursuing a single objective. 
Tuning for system support alone, as with $L_v=0.075$, worsens the dissipative behavior, while tuning for stability alone via a passivity-based approach, as with $L_v=0.3$, sacrifices the system support capability without achieving passivity either. 
Neither objective in isolation yields a device that is both supportive and stabilizing, which motivates the joint evaluation.
However, how the two characteristics combine to stabilize the system remains to be established and justified mathematically, which is the subject of the next section.
%

\section{Stabilizing Mechanisms of System Support}
\label{sec:stability}
The previous section showed that neither stronger system support nor passivation alone guarantees a stabilizing effect.
This section provides a mathematical explanation for this observation and establishes how and when system support translates into actual system stabilization.
The stabilizing effect of a device is taken as its contribution to the passivity indices of the unified certificate, and the conditions under which system support increases this contribution are derived.

\subsection{Unified Stability Certificate Based on the IQC Framework}
To assess how system support affects stability, this subsection first examines a stability criterion within the IQC framework.
The extended passivity theorem is of limited use for this purpose. 
Converter admittances are often non-passive in the low-frequency range where system support acts, and the resulting negative index neither implies instability nor reflects the support actually provided.
Meanwhile, this passivity still remains useful for addressing high-frequency interaction risks, but it leaves the missing link between system support and stability unexplained.
Restricting the passivity theorem to frequencies above this range does not resolve the issue either, since \cref{theorem: passivity theorem} requires positive realness over all frequencies and certifying stability over a partial band only does not offer rigorous guarantees.
The criterion must therefore be informative at low frequencies and, combined with admittance passivity at higher frequencies, still yield a single index valid over the entire frequency range.

The IQC framework of \cref{eq:rho_iqc} and \cref{eq:nu_iqc} provides this flexibility.
Since $\bs{Q}(\omega)$ and $\bs{S}(\omega)$ can be selected independently at each frequency and must hold for all $\omega$, a frequency-dependent choice of multipliers constitutes one rigorous stability certificate rather than a collection of partial-band conditions.
This paper adopts $\bs{Q}$ and $\bs{S}$ as frequency dependent multiplier for \cref{eq:rho_iqc} and \cref{eq:nu_iqc}
\begin{figure}[!t]
    \centering    \includegraphics[width=0.495\textwidth]{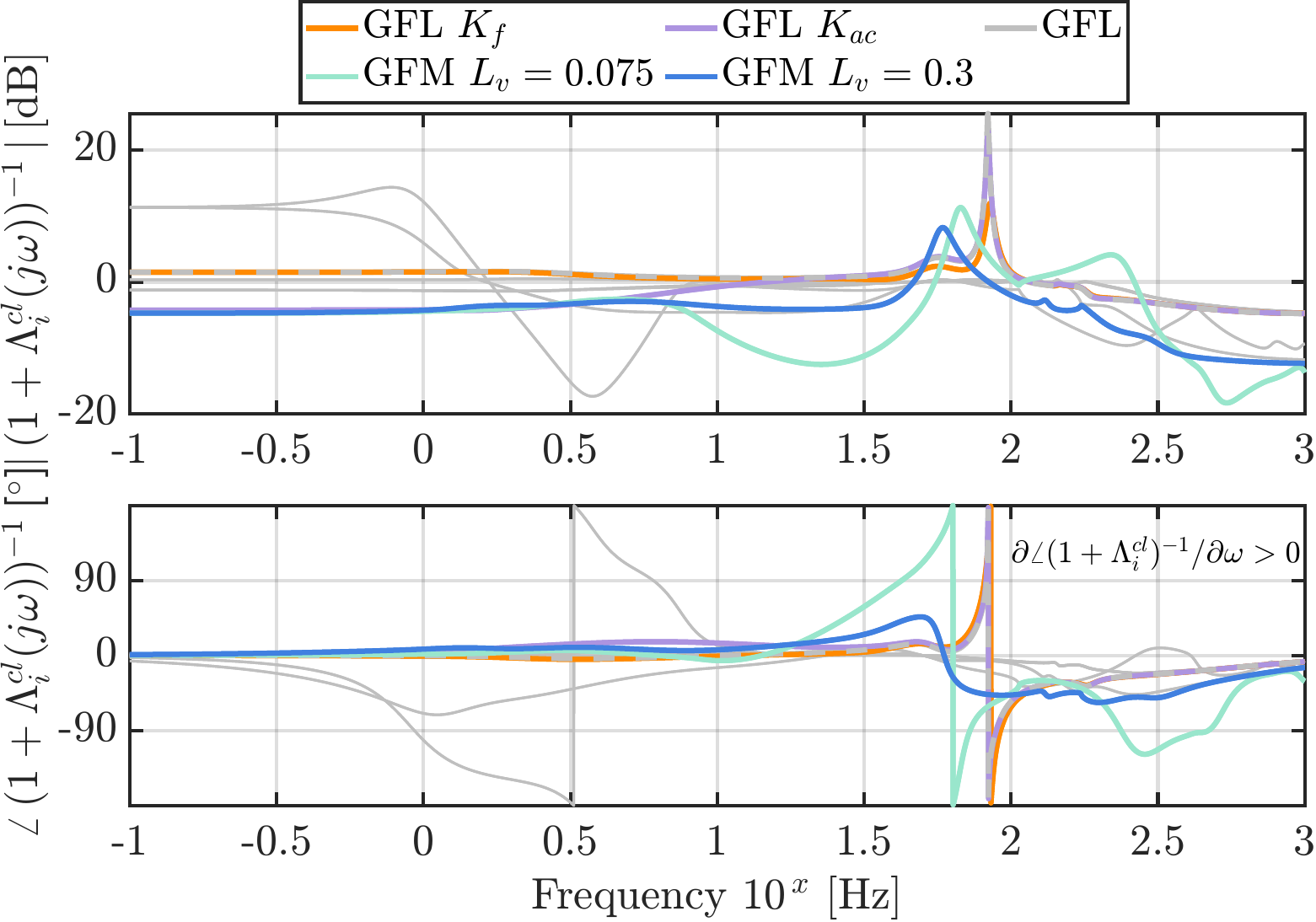}
    \caption{Phase-shift criterion-based stability analysis results.}
    \label{fig:PSC Analysis}
\end{figure}
\begin{equation}\label{eq: FD multiplier}
\boldsymbol{Q}(\omega) = \boldsymbol{0}, \qquad
\boldsymbol{S}(\omega) =
\begin{cases}
\underbrace{\begin{bmatrix} 0 & -1 \\ 1 & 0 \end{bmatrix}}_{\bs{T}}, & \omega \le \Omega_0, \\[10pt]
\begin{bmatrix} 1 & 0 \\ 0 & 1 \end{bmatrix}, & \omega > \Omega_0,
\end{cases}
\end{equation}
where the fundamental frequency $\Omega_0 = 2\pi \cdot 50$~rad/s is chosen in this paper as discussed in \cite{Rot_passivity}. 
With this selection, $\rho(\omega)$ and $\nu(\omega)$ reduce to the RP indices below $\Omega_0$ and to the conventional passivity indices above $\Omega_0$.
As a result, the rotated FD-JB of $\bs{\mathcal{J}}$ can be defined from the admittance as
\begin{equation}
    \bs{\mathcal{J}}\triangleq \underbrace{\begin{bmatrix} 0 & -1 \\ 1 & 0 \end{bmatrix}}_{\bs{T}}\bs{Y}
    \label{eq: Rotated FD-JB}
\end{equation}
where the used $\bs{\mathcal{J}}$ is inspired by the FD-JB, which was derived and bridged in \cref{eq:FD-JB,eq: vdq vtheta,eq: vd lin,eq: vq lin,eq: bridging of active power,eq: bridging of reactive power}.
Moreover, $\bs{\mathcal{J}} = \bs{J}$ holds exactly under certain conditions.
The exact conditions and the proof are given in \cref{Appendix}.
Similarly to \cref{eq: Weyl}, the nodal rotated FD-JB $\bs{\mathcal{J}}^n$ can be used to assess the nodal RP.

\begin{figure}[!t]
    \centering    \includegraphics[width=0.495\textwidth]{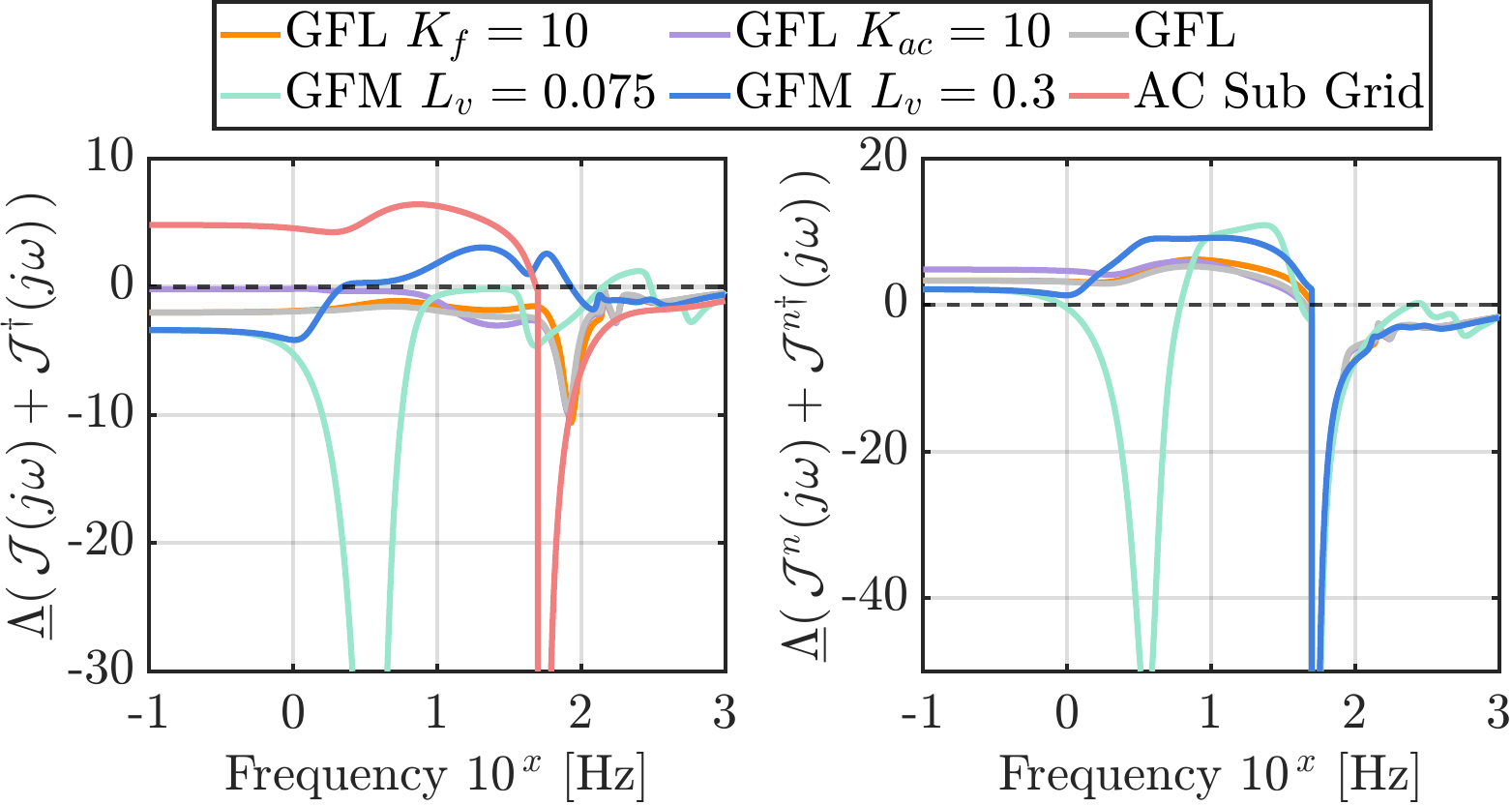}
    \caption{Device and nodal rotated passivity analysis results}
    \label{fig:Rotated Passivity Analysis}
\end{figure}
The investigated results of $\bs{\mathcal{J}}$ are presented in \cref{fig:Rotated Passivity Analysis}.
From the RP of the subgrid, abrupt decreases can be identified after $\Omega_0$. 
The nodal RP even shows significant negative values above $\Omega_0$, while it remains positive and thus passive in the low-frequency region. 
These observations motivate the selected value of $\Omega_0$ in this paper.
Section~\ref{sec: mechanisms} further explains this choice through the terms that limit each index.
In addition, contrary to intuitive expectation, the GFM $L_v=0.075$ case shows significant negative RP in the lower-frequency region regardless of its significantly large $J_{p_{ac}\theta_{ac}}$ compared to other cases.
\cref{tab:PSC Summary} summarizes the PSC results of \cref{fig:PSC Analysis} with its passivity investigation results.
This shows that all cases except GFM $L_v=0.3$ have negative passivity and RP indices at the unstable oscillatory frequency $\omega_{osc}$.
Although passivity indices can explain why GFM $L_v=0.3$ can stabilize the unstable mode around 67~Hz, they still cannot explain why the more supportive characteristic of $J_{p_{ac}\theta_{ac}}$ does not result in improvement of RP.

\subsection{Stabilizing Conditions and Mechanisms of System 
Support}
\label{sec: mechanisms}
The rotated passivity criterion in the previous subsection remains informative where system support acts. 
Building on this result, the subsection derives when and how system support actually increases the stability margin through its contribution to the certificate.

Since each passivity index is the minimum eigenvalue of a $2\times2$ Hermitian matrix, an analytical expression is readily available, which allows the indices to be written explicitly in terms of the admittance elements and, through \cref{eq: bridging of active power,eq: bridging of reactive power}, the support quantities of the FD-JB.
This reveals which elements govern the passivity index, and hence why the conventional index is ineffective for system support quantification while the RP index directly reflects it.
For any given $2\times 2$ Hermitian matrix
\begin{equation}
\bs{\mathcal{H}} =
\begin{bmatrix}
h_{11} & h_{12} \\
h_{12}^\dagger & h_{22}
\end{bmatrix},
\label{eq: arbitrary hermitian matrix}
\end{equation}
the eigenvalues $\lambda_i$ satisfy the characteristic equation
\begin{equation}
\lambda_i^2 - (h_{11} + h_{22})\lambda_i + h_{11}h_{22} - |h_{12}|^2 = 0,
\label{eq: ch equation of hermitian matrix}
\end{equation}
which yields
\begin{equation}
\lambda_{1,2} = \frac{h_{11} + h_{22}}{2}
\pm \sqrt{\left(\frac{h_{11} - h_{22}}{2}\right)^2 + |h_{12}|^2}.
\label{eq: solution of ch eq of hermitian matrix}
\end{equation}
From \cref{eq: solution of ch eq of hermitian matrix}, the minimum eigenvalue is exactly bounded by the smaller diagonal entry as
\begin{equation}
\underline{\Lambda}(\bs{\mathcal{H}}) \leq \min(h_{11}, h_{22}),
\label{eq: upper bound}
\end{equation}
with equality only when $h_{12} = 0$.
Increasing the larger diagonal entry alone therefore cannot raise the index above the smaller one.
The closed-form eigenvalues in \cref{eq: solution of ch eq of hermitian matrix} are used to examine how system support control affects the passivity and rotated passivity indices. Substituting $\bs{\mathcal{H}} = \bs{Y} + \bs{Y}^\dagger$ into \cref{eq: solution of ch eq of hermitian matrix} gives
\begin{equation}
\begin{gathered}
\underline{\Lambda}(\bs{Y}+\bs{Y}^\dagger)
= \underline{\Lambda}\!\left(\begin{bmatrix}
2\Re\{Y_{dd}\} & Y_{dq}+Y_{qd}^\dagger \\
Y_{qd}+Y_{dq}^\dagger & 2\Re\{Y_{qq}\}
\end{bmatrix}\right) \\
= \Re\{Y_{dd}\} + \Re\{Y_{qq}\}
- \sqrt{\big(\Re\{Y_{dd}\} - \Re\{Y_{qq}\}\big)^2
+ \big|Y_{dq} + Y_{qd}^\dagger\big|^2}.
\end{gathered}
\label{eq: applied roots}
\end{equation}
\begin{table}[t]
\centering
\caption{Summary of instability phenomena and passivity indices}\label{tab:PSC Summary}
\setlength{\tabcolsep}{4pt}
\begin{tabular}{c |c| c| c| c}
\hline\hline
\makecell{System\\Case\\with} & \makecell{Stability\\Conclusion\\(PSC)} & \makecell{Oscillatory\\Frequency\\ $f_{osc}$ [Hz]} & \makecell{Passivity\\ $\nu(\bs{{Y}}^n,\omega_{osc})$} & \makecell{Rotated\\Passivity\\  $\nu(\bs{\mathcal{J}}^n,\omega_{osc})$} \\
\hline\hline
\centering GFL               & $\times$ & 84.21 & $-2.07$ & $-7.84$ \\
\centering GFL $K_f$         & $\times$ & 83.44 & $-3.43$ & $-9.61$ \\
\centering GFL $K_{ac}$      & $\times$ & 82.53 & $-5.74$ & $-9.39$ \\
\centering \makecell{GFM\\$L_v = 0.075$} & $\times$ & 67.51 & $-0.05$ & $-31.86$ \\
\centering \makecell{GFM\\$L_v = 0.3$}   & $\checkmark$ & N/A  & \makecell{$\nu(\boldsymbol{Y}^n) > 0,$\\$\forall\,f>50.45$} &  \makecell{$\nu(\boldsymbol{\mathcal{J}}^n) > 0,$\\$\forall\,f <50$}\\
\hline\hline
\multicolumn{5}{l}{\footnotesize $\checkmark$: stable, $\times$: unstable by PSC around the marginally stable case.}
\end{tabular}
\end{table}
Similarly, for the rotated FD-JB in \cref{eq: Rotated FD-JB}, substituting $\bs{\mathcal{H}} = \bs{\mathcal{J}} + \bs{\mathcal{J}}^\dagger$ into \cref{eq: solution of ch eq of hermitian matrix} yields
\begin{equation}
\begin{gathered}
\underline{\Lambda}(\bs{\mathcal{J}} + \bs{\mathcal{J}}^\dagger)
= \underline{\Lambda}\!\left(\begin{bmatrix}
-2\Re\{Y_{qd}\} & Y_{dd}^\dagger-Y_{qq} \\
Y_{dd}-Y_{qq}^\dagger & 2\Re\{Y_{dq}\}
\end{bmatrix}\right) \\
= \Re\{Y_{dq}\} - \Re\{Y_{qd}\}
- \sqrt{\big(\Re\{Y_{dq}\} + \Re\{Y_{qd}\}\big)^2
+ \big|Y_{dd}^\dagger - Y_{qq}\big|^2}.
\end{gathered}
\label{eq: applied roots rotated}
\end{equation}
By \cref{eq: upper bound}, \cref{eq: applied roots} and \cref{eq: applied roots rotated} are bounded by $2\min(\Re\{Y_{dd}\}, \Re\{Y_{qq}\})$ and $2\min(-\Re\{Y_{qd}\}, \Re\{Y_{dq}\})$, respectively.
From \cref{eq: bridging of active power} and \cref{eq: bridging of reactive power}, it can be inferred that the main quantities of system support capability $\partial P/\partial\theta$ and $\partial Q/\partial|v_{ac}|$ are strongly related to $\Re\{Y_{dq}\}$ and $\Re\{Y_{qd}\}$ based on \cref{eq: applied roots rotated}.

Under the nominal voltage, $v_{d}=1.0,v_q=0.0~$p.u., and assuming that the coupling terms of the FD-JB are small compared with the diagonal, i.e. $|J_{p_{ac}\theta_{ac}}|$ and $|J_{q_{ac}v_{ac}}|\gg |J_{p_{ac}v_{ac}}|$ and $|J_{q_{ac}\theta_{ac}}|$, 
\cref{eq: applied roots rotated} is approximated as
\begin{equation}
 \underline{\Lambda}(\bs{\mathcal{J}} + \bs{\mathcal{J}}^\dagger) \approx 2 \min [ \Re\{J_{p_{ac}\theta_{ac}}\},\Re\{J_{q_{ac}v_{ac}}\} ].
\label{eq: Rotated FD-JB examination}
\end{equation}
The expression \cref{eq: Rotated FD-JB examination} shows that better support characteristics can lead to improved RP. 
However, improving only the stronger of $J_{p_{ac}\theta_{ac}}$ and $J_{q_{ac}v_{ac}}$ may result in little improvement in RP, since the RP index remains bounded by the weaker term.
It may even negatively affect RP if these control changes also affect the other terms.
In addition, the real part in \cref{eq: Rotated FD-JB examination} implies that indiscriminately improving the system-supportive characteristics, especially in magnitude and without considering the support phase response of $\bs{J}$, may also lead to adverse RP results.
For example, these aspects explain why the \textit{improved} support of $J_{p_{ac}\theta_{ac}}$ for GFM $L_v=0.075$ does not result in improved RP.

Meanwhile, \cref{eq: applied roots} also explains why certain parameters are typically effective in addressing passivity indices.
For example, a higher virtual resistance of GFM improves its passivity indices significantly, since it mainly affects the diagonal terms of $\bs{Y}$ \cite{Stabilizing_effects}.


\cref{tab:PSC Summary} also reveals that the stability of GFM $L_v = 0.3$ is not yet rigorously certified. 
Its conventional index is positive only above 50.45 Hz and its RP only below 50 Hz, leaving a narrow band between them in which neither index is positive. 
Any resonance mode or interaction risk of the interconnected system falling in this band could therefore still trigger adverse interactions that the two indices do not rule out.
Accordingly, the next subsection tests on a detailed large-scale system whether closing this gap, and thus satisfying the unified certificate over the entire frequency range, is what mitigates such interaction risks.
\begin{figure}[!t]
    \centering
    \includegraphics[width=0.495\textwidth]{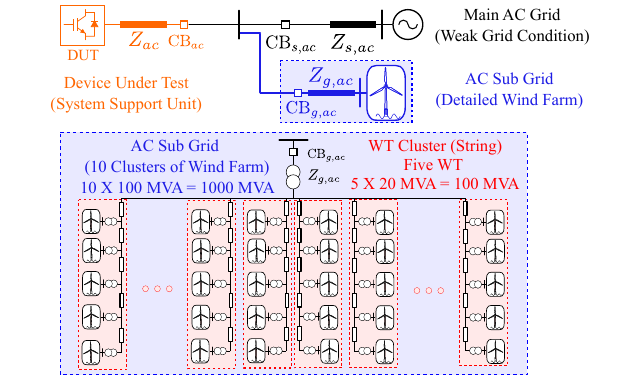}
    \caption{Detailed stabilizing test system with a large-scale wind farm.}
    \label{fig: Stabilizing Effects Test System}
\end{figure}
\begin{figure}[!t]
    \centering
    \includegraphics[width=0.495\textwidth]{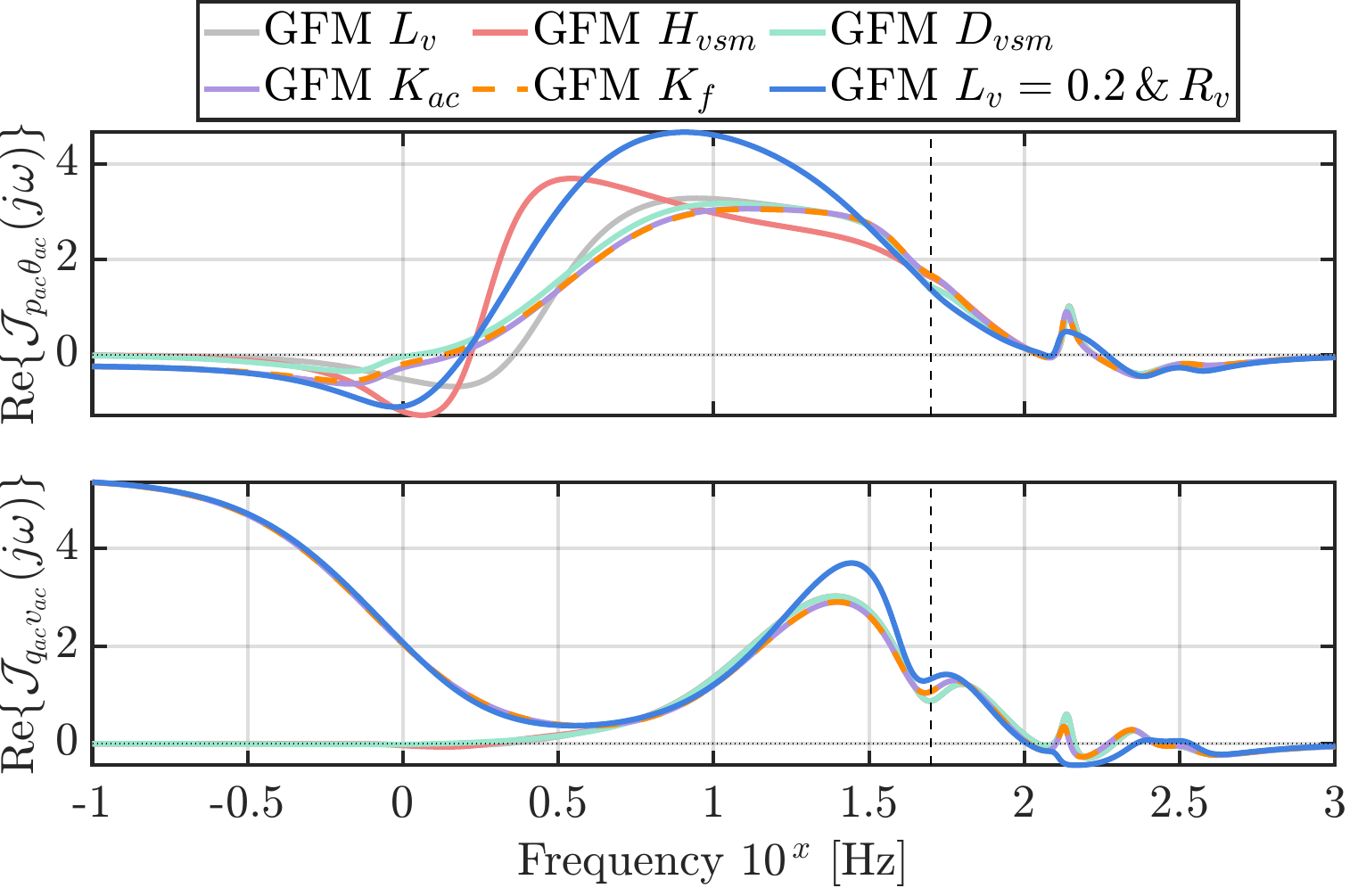}
    \caption{Real part of the rotated FD-JB for different GFM controls.}
    \label{fig: Real Part Examination of GFMs}
\end{figure}
\subsection{Verification on a Detailed Large-Scale Wind Farm System}
\begin{figure}[!t]
    \centering
    \includegraphics[width=0.495\textwidth]{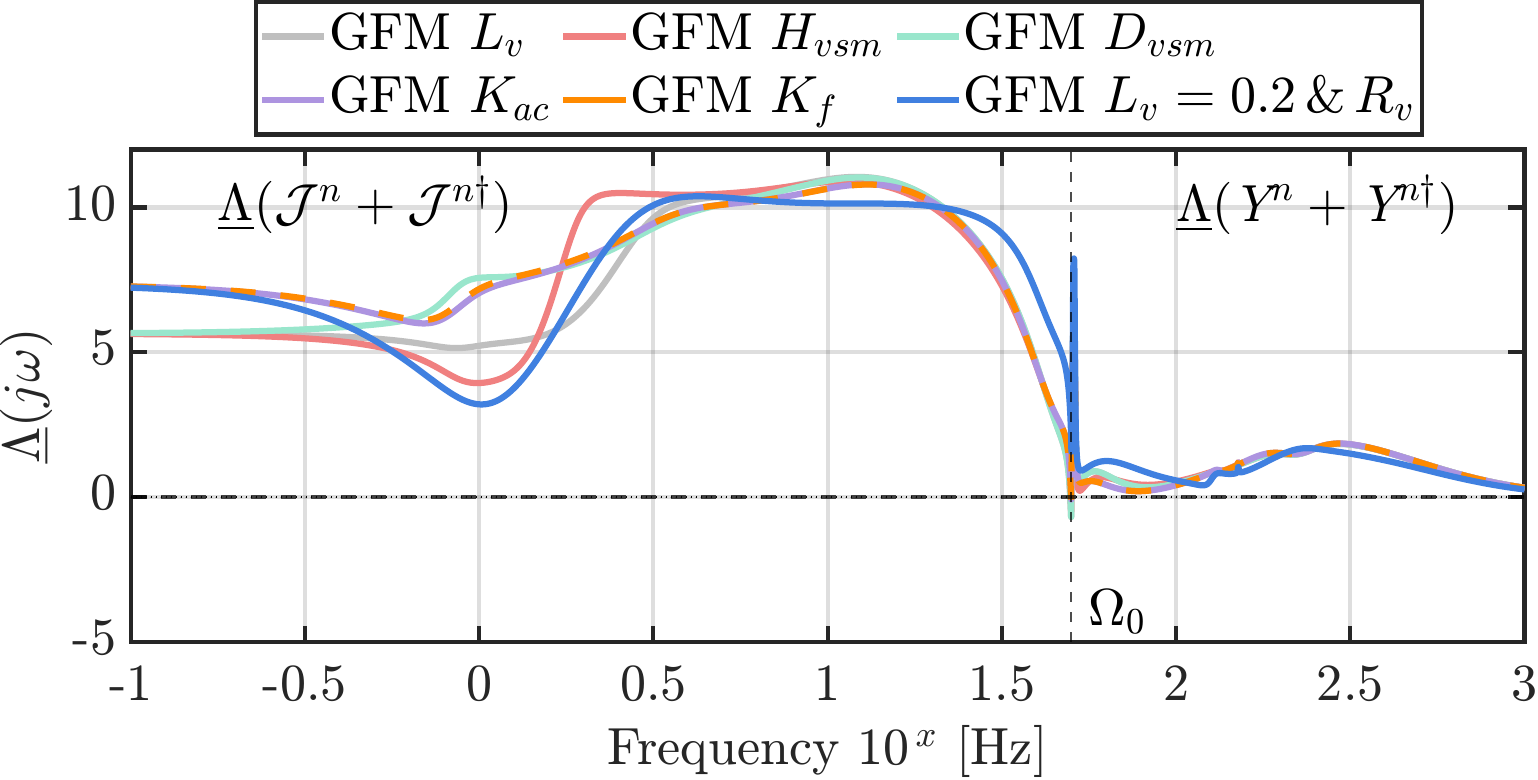}
    \caption{Unified passivity investigation results.}
    \label{fig: Unified Passivity results}
\end{figure}

As shown in \cref{eq: upper bound,eq: Rotated FD-JB examination}, the RP index below $\Omega_0$ is limited by the weaker support channel, whereas the conventional index above $\Omega_0$ is bounded by the diagonal admittance terms, which stronger support is not expected to raise.
The unified certificate of \cref{eq:iqc_stability_condition} using \cref{eq: FD multiplier} is satisfied over the entire frequency range when the RP index is positive below $\Omega_0$ and the conventional index is positive above $\Omega_0$. 
In the following, a case satisfying both conditions is referred to as the unified certificate case.
\cref{fig: Real Part Examination of GFMs} examines how each support parameter acts on the stabilizing mechanisms identified in \cref{eq: applied roots rotated} and \cref{eq: Rotated FD-JB examination}. 
\cref{fig: Unified Passivity results} examines whether the resulting unified certificate holds over the entire frequency range. 
The stabilizing effect predicted by this certificate is then validated by EMT simulation.

These conditions are examined on the detailed large-scale wind farm system of \cref{fig: Stabilizing Effects Test System}, which replaces the aggregated subgrid of \cref{fig:Testing framework of system support and stabilization} with ten clusters of 100 MVA, each formed by five 20 MVA wind turbines.
The DUT and wind turbine parameters are listed in \cref{table: Used Parameters} of \cref{sec: Appendix B Used Parameters}. 
To compare the impact of the individual GFM control parameters, they are varied from the base case with $L_v = 0.3$ (GFM $L_v$). 
First, $H_{vsm}$ is increased to $3$, then $D_{vsm}$ to $300$, $K_{ac}$ to $5$, and $K_f$ to $5$, with each step retaining the previous changes. 
Finally, $L_v$ is reduced to $0.2$ and $R_v$ is increased to $0.15$ on top of these, which corresponds to the unified case defined above.

\begin{figure}[!t]
    \centering
    \includegraphics[width=0.495\textwidth]{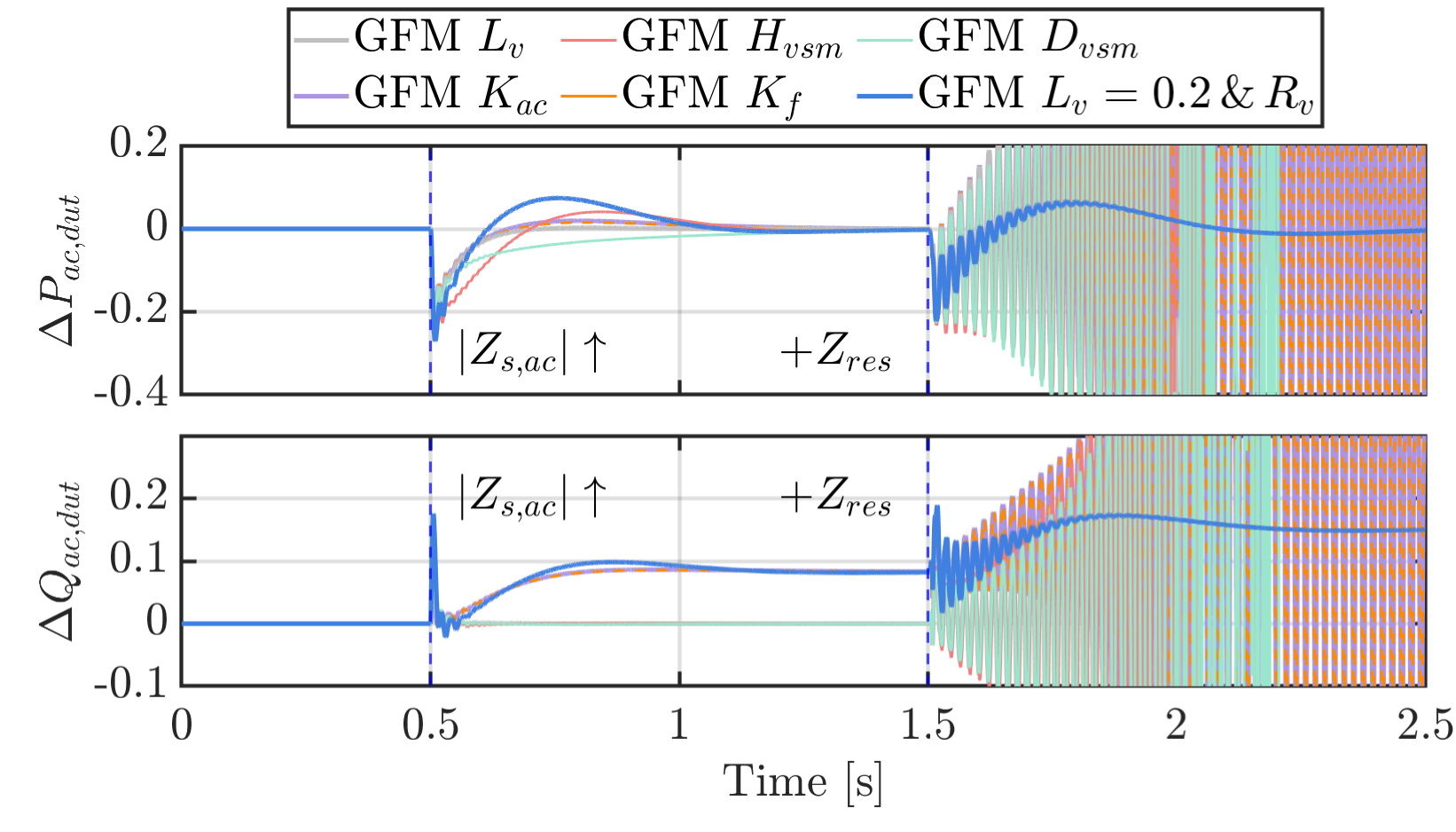}
    \caption{EMT validation of the detailed test system analysis.}
    \label{fig: EMT Verification of holistic approach}
\end{figure}
\cref{fig: Real Part Examination of GFMs} shows the real parts of the rotated FD-JB entries that govern the RP index in \cref{eq: Rotated FD-JB examination}. 
Increasing $H_{vsm}$ raises $\Re\{\mathcal{J}_{p_{ac}\theta_{ac}}\}$ around 2-3~Hz and shifts its peak toward lower frequencies, but it lowers the same entry around 1~Hz and leaves $\Re\{\mathcal{J}_{q_{ac}v_{ac}}\}$ unchanged. 
The subsequent increase of $D_{vsm}$ noticeably raises $\Re\{\mathcal{J}_{p_{ac}\theta_{ac}}\}$ between 1 and 2 Hz, as expected from its damping action on the $P_{ac}$-$\theta_{ac}$ channel, while $\Re\{\mathcal{J}_{q_{ac}v_{ac}}\}$ again remains unaffected. 
The increase in $K_{ac}$ significantly alters the real parts in the low-frequency band of $\Re\{\mathcal{J}_{q_{ac}v_{ac}}\}$, since its voltage-droop action is concentrated closer to steady state.
The frequency droop gain $K_f$ has a marginal impact, because the examined entries reflect the synchronization loop rather than the active power support driven by frequency deviations. 
Each of these steps therefore meaningfully affects at most one channel. 
This also implies that droop-type supports, which are the form of support available to GFL control, remain useful for voltage and frequency stability but offer little leverage on the sub-synchronous band where interaction risks arise or even adversely affect it. 
The last case of lower $L_v$ raises $\Re\{\mathcal{J}_{p_{ac}\theta_{ac}}\}$ around 10 Hz, where the instantaneous GFM support acts.
However, $\Re\{\mathcal{J}_{q_{ac}v_{ac}}\}$ remains low in this band, so \cref{eq: Rotated FD-JB examination} predicts no gain in the RP index.

These observations are consistent with the unified passivity results in \cref{fig: Unified Passivity results}. 
Below $\Omega_0$, the nodal RP index follows the support changes of \cref{fig: Real Part Examination of GFMs}.
The $H_{vsm}$ step raises RP in the improved support band and lowers it around 1 Hz, and the $D_{vsm}$ step raises it between
1 and 2 Hz, which is consistent with \cref{eq: Rotated FD-JB examination}.
Above $\Omega_0$, however, none of these steps meaningfully changes the conventional index, which remains negative in a narrow band just above 50 Hz, as already identified for the base GFM case in \cref{tab:PSC Summary}. 
More support therefore improves the low-frequency RP but leaves the gap between the two certified ranges untouched. 
In the unified case, the increased $R_v$ raises the diagonal admittance terms and makes the conventional index positive above $\Omega_0$, without significantly degrading the RP below.
Consistent with \cref{fig: Real Part Examination of GFMs}, its lower $L_v$ does not translate into a higher RP, since the index is then bounded by $\Re\{\mathcal{J}_{q_{ac}v_{ac}}\}$, again as \cref{eq: Rotated FD-JB examination} predicts. 
The unified case is thus the only one for which the unified certificate holds over the entire frequency range.

The stabilizing effect of the unified case is verified by EMT simulation of the detailed wind farm system, and the results are presented in \cref{fig: EMT Verification of holistic approach}. 
As in \cref{fig: Stabilizing Effects Test}, the grid impedance $|Z_{s,ac}|$ is first increased to 0.2~p.u. at $t = 0.5$ s. 
At $t = 1.5$~s, a parallel $R$-$L$-$C$ circuit with $R_p = 120~\Omega$,
$L_p = 1$~mH, and $C_p = 2.52$~mF is inserted in series with the grid
impedance, denoted as $Z_{res}$ in
\cref{fig: EMT Verification of holistic approach}.
Its resonance in the stationary frame is approximately 100.26~Hz, which
corresponds to approximately 50.26~Hz in the dq frame, within the narrow
non-passive band just above $\Omega_0$ identified in \cref{tab:PSC Summary}.
All cases withstand the first step, as GFM $L_v=0.3$ did in \cref{fig: Stabilizing Effects Test}.
The cumulative parameter changes are therefore indistinguishable under the weak-grid condition alone, because the RP index is already positive in the affected band. 
However, once the resonance mode is introduced, every case without $L_v=0.2\,\&\,R_v=0.15$ shows growing oscillations in both $\Delta P_{ac,dut}$ and $\Delta Q_{ac,dut}$, whereas the $L_v=0.2\,\&\,R_v=0.15$ case shows stable results after a short transient. 
Neither the increased inertia and damping nor the added droop gains mitigate the interaction risk of the resonance mode, which is consistent with \cref{fig: Unified Passivity results}. 

%

\section{Conclusions}
\label{sec:conclusion}
This paper has examined whether, and under what conditions, system support translates into a stabilizing effect on the interconnected system. 
It has been analytically shown that stronger support alone does not guarantee a larger contribution to the stability certificate.
The derived closed-form expressions for the RP and passivity indices identify the stabilizing mechanisms of subsystem dynamics. 
Below the fundamental frequency, the RP index is governed by system support characteristics and is bounded by the weaker of the synchronization and voltage support, so strengthening only the stronger one further has a limited effect.
Above the fundamental frequency, the conventional passivity index is bounded by the resistive characteristics of the system, which stronger support may not provide. 
These mechanisms give the unified stability certificate a physical interpretation and explain why treating the two frequency ranges separately is effective. 
The analysis therefore informs the technical specification of system support. 
A stabilizing effect of system support is guaranteed when the RP index remains positive below the fundamental frequency and the system remains dissipative above it.

\appendices
\section{Equivalence of FD-JB and rotated FD-JB}
\label{Appendix}
Based on \eqref{eq: bridging of active power} and
\eqref{eq: bridging of reactive power}, the immittance representation of the interconnected system can alternatively be expressed using the FD-JB formulation.
Considering a synchronous reference frame aligned with
the steady-state voltage vector, i.e., $v_{d,0}=|v_{ac,0}|=1.0$ p.u. 
and $v_{q,0}=0$, the FD-JB is given by
\begin{equation}
\begin{bmatrix}
\Delta Q_{ac}\\
\Delta P_{ac}
\end{bmatrix}
=
\boldsymbol{J}(s)
\begin{bmatrix}
\Delta |v_{ac}|\\
\Delta\theta_{ac}
\end{bmatrix},
\label{eq_fdjb_relation}
\end{equation}
where
\begin{equation}
\boldsymbol{J}(s)=
\underbrace{
\begin{bmatrix}
-Y_{qd}(s)&-Y_{qq}(s)\\
Y_{dd}(s)&Y_{dq}(s)
\end{bmatrix}
}_{\boldsymbol{\mathcal{J}}(s)}
+
\begin{bmatrix}
Q_0&P_0\\
P_0&-Q_0
\end{bmatrix}.
\label{eq_fdjb_full}
\end{equation}
The operating-point-dependent term may alter the zeros
of the FD-JB, potentially introducing right-half-plane
zeros. Therefore, the rotated FD-JB is defined by
excluding this term, yielding
\begin{equation}
\boldsymbol{\mathcal{J}}(s)=
\begin{bmatrix}
-Y_{qd}(s)&-Y_{qq}(s)\\
Y_{dd}(s)&Y_{dq}(s)
\end{bmatrix}
=
\boldsymbol{T}(s)\boldsymbol{Y}(s).
\label{eq_rotated_fdjb}
\end{equation}
For a nonsingular admittance matrix, the transformation
is
\begin{equation}
\begin{aligned}
\boldsymbol{T}(s)
&=\boldsymbol{\mathcal{J}}(s)
\left(\boldsymbol{Y}(s)\right)^{-1}=
\begin{bmatrix}
0&-1\\
1&0
\end{bmatrix}.
\end{aligned}
\label{eq_fdjb_rotation}
\end{equation}
Thus, the rotated FD-JB corresponds to a constant
$90^\circ$ rotation of the converter admittance.
This transformation is directly associated with the
rotated-passivity condition, which can also be recovered
within the IQC framework through an appropriate
selection of the multiplier matrices, as illustrated 
in \cref{eq: FD multiplier}-\cref{eq: Rotated FD-JB}.

Similarly, the network is represented by its rotated
FD-JB, $\boldsymbol{\mathcal{J}}^{net}(s)$.
Owing to the steady-state power balance at the
connection point, the operating-point-dependent power
terms cancel when forming the interconnected system,
resulting in
\begin{equation}
\boldsymbol{J}^{cl}(s)=
\left(\underbrace{
\boldsymbol{\mathcal{J}}^{net}(s)
+
\boldsymbol{\mathcal{J}}^{a}(s)}_{\boldsymbol{\mathcal{J}^n}}
\right)^{-1}.
\label{eq_fdjb_closed_loop}
\end{equation}
Consequently, the rotated FD-JB formulation preserves
the closed-loop stability properties while providing
an alternative representation for FD stability analysis.

\section{System Parameters}
\label{sec: Appendix B Used Parameters}
\begin{table}[!t]
\centering
\renewcommand{\arraystretch}{1.2}
\caption{Parameters of the studied system}
\label{table: Used Parameters}
\begin{tabular}{ p{1.75cm}||p{1.4cm}|>{\centering\arraybackslash}p{2.05cm}||p{1.85cm} }
\hline\hline
Parameters & Value [p.u.] & Parameters & Value [p.u.] \\
\hline
\textbf{System}       &            & PLL                                  &               \\
Voltage base          &            & $K_{p,pll}, K_{i,pll}$               & 43.17, 931.96 \\
$v_b$                 & 333.0~kV   & Time constants                       &               \\
Frequency base        &            & $T_i, T_v$                           & 0.1~ms, 2~ms  \\
$f_b$                 & 50.0~Hz    & $T_f, T_{vi}$                        & 1~ms, 2~ms    \\
Power base            &            & \textbf{Wind Farm}                   &               \\
$S_b$                 & 1000.0~MVA & Tr \& Filter                         &               \\
\textbf{Stab. Conv.}  &            & $L_c^{wt}, R_c^{wt}$                 & 0.1, 0.01     \\
Tr \& Filter          &            & Capacitance                          &               \\
$L_c, R_c$            & 0.1, 0.01  & $C_{dc}^{wt}$                        & 0.5           \\
VI                    &            & $v_{dc}$ control                     &               \\
$L_v, R_v$            & 0.15, 0.04 & $K_{p,dc}^{wt}, K_{i,dc}^{wt}$       & 1.22, 7.41    \\
Arm circuits         &            & Current control                      &               \\
$l_a, r_a$            & 0.05, 0.022 & $K_{p,i}^{wt}, K_{i,i}^{wt}$        & 0.9, 37.69    \\
GFM         &            & $P\,\&\,Q$ control                   &               \\
$H_{vsm}, D_{vsm}$    & 1.0, 100.0 & $K_{p,q}^{wt}, K_{i,q}^{wt}$         & 0.016, 31.416 \\
Current control       &            & PLL                                  &               \\
$K_{p,i}, K_{i,i}$    & 0.6, 29.62 & $K_{p,pll}^{wt}, K_{i,pll}^{wt}$     &431.73, 93196         \\
$P\,\&\,Q$ control    &            & Operating point                      &               \\
$K_{p,q}, K_{i,q}$    & 16e-3, 31.4 & $P_0, Q_0, P_0^{wt}, Q_0^{wt}$                & 1.0, 0.0, 1.0, 0.0      \\
\hline\hline
\end{tabular}
\end{table}

\bibliographystyle{IEEEtran}
\bibliography{References/ref}

@IEEEtranBSTCTL{IEEEtranBSTCTL:nodash,
  CTLdash_repeated_names = "no"
}

@book{bao2007,
  title={Process Control: The Passive Systems Approach},
  author={Bao, J. and Lee, P.L.},
  isbn={9781846288937},
  lccn={2007928319},
  series={Advances in Industrial Control},
  year={2007},
  publisher={Springer London}
}

@ARTICLE{GFM_Review,
  author={Rosso, Roberto and Wang, Xiongfei and Liserre, Marco and Lu, Xiaonan and Engelken, Soenke},
  journal={IEEE Open Journal of Industry Applications}, 
  title={Grid-Forming Converters: Control Approaches, Grid-Synchronization, and Future Trends—A Review}, 
  year={2021},
  volume={2},
  number={},
  pages={93-109},
  doi={10.1109/OJIA.2021.3074028}}

@ARTICLE{Passivity_Limit,
  author={Chen, Feifan and Wang, Xiongfei and Harnefors, Lennart and Khong, Sei Zhen and Wang, Dan and Zhao, Liang and Sou, Kin Cheong and Routimo, Mikko and Kukkola, Jarno and Sandberg, Henrik and Johansson, Karl Henrik},
  journal={IEEE Transactions on Power Electronics}, 
  title={Limitations of Using Passivity Index to Analyze Grid–Inverter Interactions}, 
  year={2024},
  volume={39},
  number={11},
  pages={14465-14477},
  doi={10.1109/TPEL.2024.3428403}}

@ARTICLE{Passivity-VSC,
  author={Harnefors, Lennart and Wang, Xiongfei and Yepes, Alejandro G. and Blaabjerg, Frede},
  journal={IEEE Journal of Emerging and Selected Topics in Power Electronics}, 
  title={Passivity-Based Stability Assessment of Grid-Connected {VSC}s—An Overview}, 
  year={2016},
  volume={4},
  number={1},
  pages={116-125},
  doi={10.1109/JESTPE.2015.2490549}}

@ARTICLE{Dey2023,
  author={Dey, Kaustav and Kulkarni, A. M.},
  journal={IEEE Transactions on Power Systems}, 
  title={Passivity-Based Decentralized Criteria for Small-Signal Stability of Power Systems With Converter-Interfaced Generation}, 
  year={2023},
  volume={38},
  number={3},
  pages={2820-2833},
  doi={10.1109/TPWRS.2022.3192302}}

@book{Kundur,
    author = {P. Kundur},
    edition = {First},
    publisher = {McGraw-Hill},
    title = {Power System Stability and Control},
    year = {1994}
}

@INPROCEEDINGS{FDJB2,
  author={Shah, Shahil and Yan, Weihang and Koralewicz, Przemyslaw and Gevorgian, Vahan and Ramasubramanian, Deepak and Wallen, Robb and Hoke, Anderson and Kroposki, Benjamin and Mather, Barry},
  booktitle={2023 IEEE Power \& Energy Society General Meeting (PESGM)}, 
  title={A Testing Framework for Grid-Forming Resources}, 
  year={2023},
  volume={},
  number={},
  pages={1-5},
  doi={10.1109/PESGM52003.2023.10252438}}

@INPROCEEDINGS{Cifuentes2024,  
author={{Cifuentes Garcia}, Francisco J. and Sakinci, \:Ozg\:ur Can and Beerten, Jef},  
booktitle={CIGRE Paris 2024},
title={Improved dynamic Voltage Control based on Network Sensitivity Characteristics},
year={2024},  volume={},  number={B4-10882-2024},  pages={1-12}}

@ARTICLE{Gen_Pass_Sens,
  author={Lee, Dongyeong and {Cifuentes Garcia}, Francisco J. and Beerten, Jef},
  journal={IEEE Transactions on Power Systems}, 
  title={Generalized Passivity Sensitivity Methodology for Small-Signal Stability Analysis in Converter-Dominated Power Systems}, 
  year={2026},
  volume={},
  number={},
  pages={1-14},
  doi={10.1109/TPWRS.2026.3708060}}

@ARTICLE{On-Relationship,
  author={Zhang, Chen and Zong, Haoxiang and Cai, Xu and Molinas, Marta},
  journal={IEEE Transactions on Power Systems}, 
  title={On the Relation of Nodal Admittance- and Loop Gain-Model Based Frequency-Domain Modal Methods for Converters-Dominated Systems}, 
  year={2023},
  volume={38},
  number={2},
  pages={1779-1782},
  doi={10.1109/TPWRS.2022.3233759}}

@ARTICLE{Root-Cause,
  author={Zhu, Yue and Gu, Yunjie and Li, Yitong and Green, Timothy C.},
  journal={IEEE Transactions on Power Systems}, 
  title={Impedance-Based Root-Cause Analysis: Comparative Study of Impedance Models and Calculation of Eigenvalue Sensitivity}, 
  year={2023},
  volume={38},
  number={2},
  pages={1642-1654},
  doi={10.1109/TPWRS.2022.3179143}}

@book{Khalil2002,
  author    = {Hassan K. Khalil},
  title     = {Nonlinear Systems},
  edition   = {3rd},
  publisher = {Prentice Hall},
  year      = {2002},
  address   = {Upper Saddle River, NJ}
}

@techreport{Stability_Market,
    title ={{Electricity Markets Roadmap}},
    author={{NESO}},
    year        = {2026}
}

@techreport{ENTSOE_GFM_Capabilities,
    title       = {{Grid Forming Capability of Power Park Modules}},
    author      = {{ENTSO-E}},
    institution = {European Network of Transmission System Operators for Electricity},
    year        = {2024}
}

@techreport{Market_Pending,
    title       = {{Stability Short-Term Market Update}},
    author      = {{NESO}},
    year        = {2026}
}

@techreport{AEMO_GFM_Spec,
    title       = {{Voluntary Specification for Grid-forming Inverters}},
    author      = {{Australian Energy Market Operator (AEMO)}},
    year        = {2023}
}

@misc{ESIG_Test,
  author={ESIG},
  booktitle={}, 
  title={Testing the Performance of Grid-Forming Resources: Test Methods and Performance Metrics for Evaluating the Voltage Source Behavior of Grid-Forming Resources}, 
  year={2025},
  number={},
  pages={}}

@INPROCEEDINGS{IET_Supporting,
  author={Lee, Dongyeong and Avdiaj, Eros and Beerten, Jef},
  booktitle={22nd IET International Conference on AC and DC Power Transmission (ACDC Europe 2026)}, 
  title={Assessing system support capabilities for {AC}/{DC} grids with different control designs of power converters}, 
  year={2026},
  volume={2026},
  number={},
  pages={279-284},
  doi={10.1049/icp.2026.2306}}

@ARTICLE{Unified_Passivity,
  author={Chen, Feifan and Khong, Sei Zhen and Wang, Xiongfei and Harnefors, Lennart},
  journal={IEEE Transactions on Power Electronics}, 
  title={Unified and Flexible Frequency-Domain Stability Assessment Framework for Power-Electronic-Based Power Systems}, 
  year={2025},
  volume={40},
  number={10},
  pages={14307-14312}}

@ARTICLE{PSC,
  author={Saad, Amr and {Cifuentes Garcia}, Francisco J. and Lee, Dongyeong and Beerten, Jef},
  journal={IEEE Transactions on Power Systems}, 
  title={Unstable Oscillatory Modes Estimation in the Frequency Domain}, 
  year={2026},
  volume={},
  number={},
  pages={1-4},
  doi={10.1109/TPWRS.2026.3718727}}

@ARTICLE{Stabilizing_effects,
  author={Lee, Dongyeong and Avdiaj, Eros and {Cifuentes Garcia}, Francisco Javier and Beerten, Jef},
  journal={IEEE Transactions on Power Systems}, 
  title={Control Design Impacts of Grid-Forming {STATCOM}s for Wind Farm Systems: Weak-Grid Integration and Stabilizing Effects}, 
  year={2026},
  volume={41},
  number={5},
  pages={3792-3804},
  doi={10.1109/TPWRS.2026.3673937}}

@ARTICLE{Rot_passivity,
  author={Saad, Amr and Avdiaj, Eros and Beerten, Jef},
  journal={IEEE Transactions on Power Delivery}, 
  title={Rotated Passivity of Transmission Lines: Exact Applicability Conditions and Stability Implications}, 
  year={2026},
  volume={},
  number={},
  pages={1-4},
  doi={10.1109/TPWRD.2026.3719095}}

@ARTICLE{Balarko_SystemNeeds,
  author={Chaudhuri, Balarko and Ramasubramanian, Deepak and Matevosyan, Julia and O’Malley, Mark and Miller, Nick and Green, Tim and Zhou, Xiaoyao},
  journal={IEEE Power and Energy Magazine}, 
  title={Rebalancing Needs and Services for Future Grids: System Needs and Service Provisions With Increasing Shares of Inverter-Based Resources}, 
  year={2024},
  volume={22},
  number={2},
  pages={30-41},
  doi={10.1109/MPE.2023.3342113}}

@ARTICLE{Chen_RP,
  author={Chen, Feifan and Wang, Xiongfei and Harnefors, Lennart and Zhen Khong, Sei and Kukkola, Jarno and Routimo, Mikko and Zhao, Liang and Wang, Dan and Sandberg, Henrik and Cheong Sou, Kin and Henrik Johansson, Karl},
  journal={IEEE Transactions on Smart Grid}, 
  title={Assessment, Cause Localization, and Mitigation for Small-Signal Stability Risks in Multi-Parallel Grid-Forming Converter Systems}, 
  year={2025},
  volume={16},
  number={6},
  pages={5128-5143},
  doi={10.1109/TSG.2025.3606195}}

\vfill
\end{document}